%% file: main.tex
\documentclass{JFM-FLM_Au}   

\usepackage{amsmath}
\usepackage{bm}
\usepackage{float}
\usepackage{epstopdf, epsfig}
\usepackage{caption}
\usepackage{subcaption}
\usepackage{amsmath}
\usepackage{amssymb}
\usepackage{color}
\usepackage{placeins}
\usepackage{newtxtext}
\usepackage{newtxmath}

\RestyleAlgo{ruled}
\SetAlgoVlined

\let\Gamma\rmGamma   \let\Delta\rmDelta     \let\Theta\rmTheta
\let\Lambda\rmLambda \let\Xi\rmXi           \let\Pi\rmPi
\let\Sigma\rmSigma   \let\Upsilon\rmUpsilon \let\Phi\rmPhi
\let\Psi\rmPsi       \let\Omega\rmOmega

\lefttitle{B. Barthel Sorensen}                               
\righttitle{A unified theory of modal analysis in fluid flows} 

\title{A unified theory of modal analysis in fluid flows}

\author{Benedikt Barthel Sorensen\aff{1}}

\affiliation{\aff{1}Massachusetts Institute of Technology, Cambridge, MA, 02139, USA}   

\corresau{Benedikt Barthel Sorensen, \email{bbarthel@mit.edu}}        

\begin{document}
\maketitle

\begin{abstract}
We introduce a unified theory of equations-driven modal analysis for dynamical systems. From the Freidlin–Wentzell theorem we derive a system of first order Hamilton's canonical equations, which for nonlinear dynamics give rise to the instanton equations \citep{grafke_instanton_2015} and for linearized dynamics admits  modal solutions which we term canonical modes. These modes may be defined as being orthonormal in space-time over a fixed time window or continuously orthonormal in space for all time. In the former case we show that canonical modes correspond to the time domain formulation of resolvent modes \citep{mckeon_critical-layer_2010,ballouz_wavelet-based_2024}. In the latter case we show that when the adjoint momentum is constrained to live in the subspace of the response, canonical modes reduce to optimally time dependent (OTD) modes \citep{babaee_minimization_2016}. Since our system of Hamilton's equations is first order in time, they may be integrated in time and do not require forming any large space-time operators. This allows us to compute resolvent modes for arbitrarily time varying 2D and 3D flows. We also discuss the observation noted in \citep{AmiriMargavi2024} that forced OTD modes converge to resolvent modes under harmonic forcing. \textit{This is a prepublication copy with extra mathematical detail for the interested reader. }
\end{abstract}


\input{introduction}

\input{background}

\input{canon_modes}

\input{canon_modes_otd}

\input{canon_modes_ra}

\section{Results}\label{sec:results}
\input{results_instant}
\input{results_space_time}
\input{discussion}
\FloatBarrier


\FloatBarrier
\begin{bmhead}[Acknowledgments.]
This project has spanned many years and is the culmination of my time as a graduate student and postdoc. I would like to thank my two mentors, Beverley McKeon and Themis Sapsis, the pioneers of resolvent and OTD theory respectively, without whom none of this would have been possible. I would also like to thank Mnerh Alqahtani for introducing me to instantons which were exactly the droids I was looking for. 
\end{bmhead}

\begin{bmhead}[Funding.]
This research received no specific grant from any funding agency, commercial or not-for-profit sectors.
\end{bmhead}

\begin{bmhead}[Declaration of interests.]   
The author reports no conflict of interest.
\end{bmhead}

\begin{bmhead}[Data availability statement.]
The DNS code used to generate the Couette flow data used in \S\ref{sec:results_space_time} can be found at \url{https://github.com/ben-barthel/NSE.m}. The code used to generate all the results described here can be found at \url{https://github.com/ben-barthel/Canonical_Modes}.
\end{bmhead}

\begin{bmhead}[Author ORCID.]
B. Barthel Sorensen, https://orcid.org/0000-0002-6890-5047
\end{bmhead}

\begin{appen}
\input{appendix_solver}

\input{appendix_numerics}

\end{appen}

\bibliographystyle{jfm}
\bibliography{references_clean}   
\end{document}

%% file: introduction.tex
\section{Introduction}
Turbulent flows are challenging to simulate due to their vast range of scales and the complex nonlinear interactions thereof. Furthermore, even when data is available -- from simulation or experiment -- this same complexity makes analysis of this data difficult. Fortunately, turbulent flows are observed to exhibit predictable coherent structures and instability mechanisms. Broadly speaking, modal analysis encompasses a set of tools to overcome both the challenges of numerical prediction and data analysis. One branch of modal analysis are \textit{data-driven} techniques such as proper orthogonal decomposition (POD) \citep{sirovich_turbulence_1987,aubry_dynamics_1988,aubry_spatiotemporal_1991}, its spectral counterpart (SPOD) \citep{lumley_structure_1967,picard_pressure_2000,schmidt_guide_2020}, and dynamic mode decomposition (DMD)\citep{schmid_dynamic_2010} aim to extract coherent structures directly from data. 
POD and its variants treat turbulent flows (snapshots for POD, or trajectories for SPOD) as realizations of a stochastic process and computes the spatial or spatio-temporal structures which best describe the data in the mean. DMD on the other hand computes the eigenmodes of the best fit linear system that describes the data. The reader is referred to the excellent review by \citet{taira_modal_2017,taira_modal_2020} for more details. 
The other branch are the \textit{equations-driven} techniques, which are the focus of this work.
The most notable among these are resolvent analysis \citep{mckeon_critical-layer_2010} and optimally-time-dependent (OTD) theory \citep{babaee_minimization_2016}. There exist established connections between equations- and data-driven techniques, namely between resolvent and SPOD \citep{towne_spectral_2018} as well as between resolvent and DMD \citep{sharma_correspondence_2016}. The connection between resolvent and OTD has not been fully explored, despite both being derived from the same functional \citep{babaee_minimization_2016,barthel_variational_2022} The current work aims to unify these two equations-driven techniques. The connection between the theory presented here and the aforementioned data-driven methods will be included in future revisions of this manuscript.

Resolvent analysis (RA) is a framework for studying turbulence by interpreting the nonlinearity of the Navier-Stokes equations (NSE) as a forcing to the linear dynamics \citep{mckeon_critical-layer_2010,sharma_coherent_2013,mckeon_engine_2017}. These ideas originated with \citep{trefethen_hydrodynamic_1993} and \citep{jovanovic_componentwise_2005} who analyzed the response of linearly stable flow to external forcing and perturbation. This idea was extended to turbulent flows by \citet{mckeon_critical-layer_2010} whose innovation was to interpret the nonlinearity of the NSE as an intrinsic forcing which played a role analogous to the external forcing considered in previous work. This conceptual framework was built on ideas from control theory, in which the (inverse of) the linear dynamics acts as a transfer function from the forcing to the velocity response, which then feeds back into the nonlinear forcing \citep{barthel_closing_2021,Burton2026}.  Practically, a singular value decomposition (SVD) of the (inverse) linear operator provides two distinct orthonormal bases (left and right singular modes) for the response and the forcing, ordered by a set of singular values which quantify the linear amplification of the system. An alternative theoretical interpretation of resolvent analysis was recently proposed by \citet{barthel_variational_2022} in which the resolvent modes are defined as stationary points of a constrained variational problem. The resulting modes are mathematically equivalent, yet the variational formulation circumvents the reliance on inverting the linear dynamics -- an operation which is both analytically cumbersome and numerically expensive. However, the functional defined in \citep{barthel_variational_2022} whose stationary points define the resolvent modes was introduced without theoretical justification. A physical interpretation of the functional or its stationary points as well as an explanation of \textit{why} the variational and SVD definitions were equivalent were lacking. Another challenge of the resolvent framework is that in the vast majority of settings it is formulated in the frequency domain and thus restricted to the study of statistically stationary flows. This restriction has been relaxed through harmonic resolvent analysis which extends the framework to time periodic base flows using Floquet theory \citep{padovan_analysis_2020,PadovanRowley2022,SafariYeh2026,Farghadan2024,IslamSun2025,IslamSun2026} and general time varying flows using wavelet transforms \citep{ballouz_wavelet-based_2024,ballouz_transient_2025,lopez-doriga_sparse_2024}. In most cases, resolvent analysis of time varying flows is still based on an SVD of the resolvent operator which when defined in space-time -- for dimensions greater than one -- generally requires intractably large amounts of memory. However, recent work has aimed to relax this requirement through matrix-free methods \citep{martini_efficient_2021,Farghadan2024,Farghadan2025,KanchiHe2026}.

Time-varying base flows have traditionally been studied through direct-adjoint optimization over the space of initial conditions \citep{Biau2016, XuSongAvila2021, PierSchmid2021}.
An alternative strategy is the framework of optimally time dependent (OTD) modes \citep{babaee_minimization_2016,blanchard_analytical_2019,blanchard_stabilization_2019,Donello2022} and its forced counterpart (f-OTD) \citep{AmiriMargavi2024}. This approach -- built explicitly for the study of transient instabilities -- derives a coupled system of ordinary differential equations (ODEs) describing a set of orthonormal modes that correspond to the most unstable directions in phase space. This is particularly useful in fluid applications where the underlying linear dynamics are often highly non-normal meaning they do not have orthogonal eigenmodes. This means that an initial condition can experience significant transient growth even when the dynamics are asymptotically stable and a large number of eigenmodes are needed to accurately follow the evolution of that initial condition. OTD modes on the other hand are orthonormal by construction and are able to efficiently track such non-normal growth using very few modes. For example, \citet{kern_transient_2021} used OTD modes to identify the critical mechanisms driving the transition to turbulence in pulsating channel flow, while \citep{blanchard_control_2019} demonstrated that OTD modes can be used to generate control laws to suppress instabilities. Furthermore, OTD modes have several favorable asymptotic properties which enable reduced order models for otherwise computationally prohibitive calculations such as finite time Lyapunov exponent (FTLE) fields \citep{babaee_reduced-order_2017}. While there are multiple physical interpretations of what OTD modes represent, the original work by \citet{babaee_minimization_2016} defined a functional identical to the one used by \citet{barthel_variational_2022} to derive the Euler-Lagrange equations whose solutions define resolvent modes. However, instead of deriving the full Euler-Lagrange equations, \citet{babaee_minimization_2016} varied the functional \textit{only} with respect to the time derivative, not the full state -- thus arriving at the first order (in time) OTD equations. This common origin point invites the question of how these two seemingly distinct modal analysis techniques are related? Especially, as the variational origin of resolvent modes has been generally overlooked by the community.

Deriving dynamical equations using the calculus of variations -- also known as analytical mechanics -- has a long history in contemporary physics dating back to the principles of virtual work \citep{dalembert_traite_1743} and least action \citep{hamilton_xv_1834,hamilton_vii_1835}. While we make no attempt to summarize 300 years of research, we do note that variational approaches of course have a long history in fluid mechanics as well \citep{schmid_stability_2001, schmid_analysis_2014} and refer the interested reader to any classical text on the subject such as for example \citet{lanczos_variational_1970}. Specifically, deriving the Euler-Lagrange equations defining the stationary points of some functional is a common feature of many modeling approaches. However, in many cases the resulting equations are second order in time, and thus not amenable to straightforward integration in time. Hamiltonian mechanics \citep{hamilton_xv_1834,hamilton_vii_1835}, addresses this shortcoming through a Legendre transformation which doubles the dimension of the problem, but reduces the resulting dynamical equations to first order. Hamiltonian mechanics is common in other fields of control theory and physics but is infrequently applied in fluid mechanics.  However, we do note recent work by \citet{DeGiuli2025} which links the control theoretic perspective to dynamical systems in general and \citet{sanders_canonical_2024} which suggests that Hamiltonian mechanics may provide an alternative approach to proving the existence and uniqueness of solutions to the Navier-Stokes equations. In this work we aim to use Hamiltonian mechanics to derive a unified theory of modal analysis from which resolvent and OTD modes may be derived under relevant simplifying assumptions. 

Generally speaking, both resolvent analysis and OTD theory aim to describe the types of structures and instabilities we \textit{expect} to observe in a turbulent dynamical system.  With this in mind, we begin our search for a common origin in another branch of mathematics not common in fluid mechanics, large deviation theory (LDT). Large deviation theory is generally concerned with quantifying the probability of rare events in some relevant asymptotic limit \citep{dembo_large_2010,freidlin_random_2012}. Specifically, we identify the common origin as the Freidlin-Wentzell theorem -- which describes the asymptotic behavior of stochastically forced dynamical systems.  From this theorem, we derive a set of first order Hamilton's equations whose solutions we refer to as canonical modes, which depending on the assumptions include resolvent modes -- in both time and frequency -- as well as OTD modes as special cases. In the resolvent case the first order nature of our dynamical equations allows transient resolvent modes to be computed via time integration enabling both two and three dimensional resolvent analysis about arbitrarily time varying velocity profiles without the need to form, store, or invert prohibitively large space-time matrices. We also derive the connection between OTD and resolvent modes with our canonical mode framework as the common ancestor. The rest of this article is organized as follows. In \S \ref{sec:theory} we provide an overview of large deviation theory and the Freidlin-Wentzell theorem. We present our theory and accompanying computational strategies in \S \ref{sec:can_modes}-\ref{sec:can_modes_ra}. We then validate our method and demonstrate its capability on a simplified toy problem as well as 1, 2, and 3 - dimensional flows in \S \ref{sec:results}. We conclude with a discussion of the significance of our results in \S \ref{sec:discussion}.

%% file: background.tex
\section{Theory}\label{sec:theory}

\subsection{System Formulation}
Consider a dynamical system such as the Navier-Stokes equations (NSE) which we may write generically as
\begin{equation}\label{eq:sys}
    \dot{\mathbf{q}}\left(\mathbf{x},t\right) = \mathbf{F}\left(\mathbf{q}\left(\mathbf{x},t\right)\right) 
\end{equation} 
where $\mathbf{q}\left(\mathbf{x},t\right) $ is a vector field defined on some spatial domain $\mathbf{x} \in \Omega$. To simplify the notational burden we will consider the spatially discretized version of (\ref{eq:sys})
\begin{equation}\label{eq:sys_disc}
        \dot{\mathbf{q}}(t) = \mathbf{F}\left(\mathbf{q}(t)\right) 
\end{equation}
where now $\mathbf{q}(t) \in \mathbb{C}^{n}$ is a generally complex valued vector and $n$ is the number of spatial degrees of freedom multiplied by the number of variables. In this work we are specifically concerned with instabilities of fluid systems and to this end we decompose the solution into a \textit{known} base state $\mathbf{q}_0$ and an \textit{unknown} fluctuation $\mathbf{q}'$ 
\begin{equation}
    \mathbf{q}(t) = \mathbf{q}_0(t) + \mathbf{q}'(t).
\end{equation}
The base flow could be a specific trajectory (or exact solution) to the same dynamical system \citep{babaee_minimization_2016}, or a spatial or temporal average of a turbulent flow \citep{mckeon_critical-layer_2010}, or a projection onto a subset of scales \citep{marston_generalized_2016}\footnote{All of these cases are discussed in \S\ref{sec:results}}. In any case, we may write down a dynamical system governing the fluctuation $\mathbf{q}'$ which depends parametrically on the base flow $\mathbf{q_0}$
\begin{equation}\label{eq:sys_fluc}
    \dot{\mathbf{q}}(t) = \mathbf{f}(\mathbf{q}(t);\mathbf{q}_0(t))
\end{equation}
where we have dropped the $'$ for simplicity. In this work we are concerned with dynamical systems of this form -- and all variables should be understood as representing fluctuations about some \textit{known} base flow. The crucial takeaway is that we assume that (\ref{eq:sys_fluc}) has an equilibrium point $\bar{\mathbf{q}} = 0$ such that $\mathbf{f}(\bar{\mathbf{q}};\mathbf{q}_0) = 0$ corresponding to the unperturbed base trajectory. Thus any nonzero $\mathbf{q}$ represents fluctuations or deviations from that baseline.  To minimize notational clutter, we drop reference to the implicit dependence of the dynamics on the base state $\mathbf{q_0}$ moving forward. 
Furthermore, this work is concerned with deriving orthonormal representations of flow structures, and thus it is crucial to define an inner product
\begin{equation}
    \langle \mathbf{a},\mathbf{b}\rangle \equiv \mathbf{a}^{\dagger}\mathbf{W}\mathbf{b}
\end{equation}
and induced norm
\begin{equation}
    \|\mathbf{a}\| \equiv \sqrt{\mathbf{a}^{\dagger}\mathbf{W}\mathbf{a}}
\end{equation}
where $\mathbf{W}$ is a Hermitian, but not necessarily diagonal weight matrix defining the quadrature in discrete space.  Here the superscript $\mathbf{a}^{\dagger}$ denotes the adjoint, which in practice is the transpose $\mathbf{a}^T$ for real variables and the conjugate transpose $\mathbf{a}^H$ for complex variables.

\subsection{Large Deviation Theory}\label{sec:LDT}
Next we review the basics of Large Deviation Theory (LDT) as applied to dynamical systems. As a whole, LDT is a general asymptotic theory for quantifying the statistics of rare events \citep{dembo_large_2010,freidlin_random_2012}. We make no attempt to summarize all of LDT here and focus only on its application to stochastically forced dynamical systems.
The following derivation is focused on the key aspects of the theory and we refer the interested reader to the classical text \citep{freidlin_random_2012} for a more rigorous discussion. 
Consider a general stochastically forced form of the fully nonlinear system (\ref{eq:sys_fluc})
\begin{equation}\label{eq:sys_sde}
        \dot{\mathbf{q}}\left(t\right) = \mathbf{f}\left(\mathbf{q}\left(t\right)\right) + \sqrt{\epsilon} \boldsymbol{\eta}\left(t\right)
\end{equation}
where the stochastic forcing $\boldsymbol{\eta}\left(t\right)$ is assumed to be a Gaussian process with zero mean $E[\boldsymbol{\eta}\left(t\right)] = \textbf{0}$ and delta correlated in time $E[\boldsymbol{\eta}\left(t_1\right)\boldsymbol{\eta}\left(t_2\right)] = \boldsymbol{\Sigma }\delta(t_1-t_2 )$. Here $\boldsymbol{\Sigma} \in \mathbb{R}^{n\times n}$ is the spatial noise covariance and the parameter $\epsilon$ is assumed to be small. 
Recall that by construction, (\ref{eq:sys_sde}) has an equilibrium solution (stationary point) $\bar{\mathbf{q}} = 0$ for $\epsilon \equiv 0$. Furthermore, in the limit of $\epsilon \rightarrow 0$ we expect the fluctuation to mostly remain within an $\sqrt{\epsilon}$ neighborhood of $\bar{\mathbf{q}} = 0$. However, if the system exhibits transient instabilities the state will occasionally deviate -- perhaps drastically -- from this $\epsilon$ neighborhood of the base trajectory. We will denote such a deviation as $A_z$ where $z$ denotes some parametrization of the deviation. For example, in the context of extreme events we may be interested in the fluctuation reaching a certain amplitude $z$ in a finite time interval $T$. In that case we would have 
\begin{equation}\label{eq:event_ee}
    A_z:= \{\mathbf{u} \in  \mathbb{C}^{n}_{[0,T]}: \mathbf{u}(0) = 0, \mathbf{u}(T)=z\}.
\end{equation}
Alternatively, one may be interested in the norm (energy) of the fluctuation reaching a certain level
\begin{equation}\label{eq:event_norm}
    A_z:=  \{ \mathbf{u} \in  \mathbb{C}^{n}_{[0,T]}: \|\mathbf{u}\|^2 =  z \}.
\end{equation}
Motivated by the variational calculus to follow we define an extreme event through the introduction of a generally vector valued parametric function $\mathbf{g}(u;z)$ such that  
\begin{equation}\label{eq:event}
    A_z:=  \{ \mathbf{u} \in  \mathbb{C}^{n}_{[0,T]}: \mathbf{g}(\mathbf{u};z) =0 \}.
\end{equation}
Other types of definitions of rare events are possible, but not explored here. However, it is implicitly assumed that $A_z$ lies outside of the attractor of the unperturbed system.  Simply stated, large deviation theory (LDT) is then concerned with quantifying the probability that $\mathbf{q}$ will achieve some $A_z$ in the limit as $\epsilon \rightarrow 0$,
\begin{equation}\label{eq:event_prob}
    p_z(z) \equiv \lim_{\epsilon\rightarrow 0} \mathbb{P}\left[A_z\right].
\end{equation}
To derive this probability we begin with the Gaussian stochastic forcing $\eta(t)$, whose pdf takes the form
\begin{equation}
p_\eta(\eta) \sim e^{-\frac{1}{2}\int\boldsymbol{\eta}^T \Sigma^{-1} \boldsymbol{\eta}dt}.
\end{equation}
Now assume we are interested in the expectation of the state $\mathbf{q}$ within the subset $A_z$. To this end we make the change of variables from $\boldsymbol{\eta}\rightarrow\mathbf{q}$ using (\ref{eq:sys_sde}) which results in an expression for the expectation of the form
\begin{equation}\label{eq:LDT_expectation_q}
    \mathbb{E}\left[O(\mathbf{q} \in A_z)\right]  \sim \int_{\mathbf{q} \in A_z} e^{-\frac{1}{\epsilon}S(\mathbf{q})}O(\mathbf{q}) d\mathbf{q}
\end{equation}
where the exponent in the above equation is given by
\begin{equation}\label{eq:functional}
    S(\mathbf{q}) = \frac{1}{2}\int_0^T\left( \dot{\mathbf{q}} -   \mathbf{f}\left(\mathbf{q}\right) \right)^T\boldsymbol{\Sigma}^{-1} \left( \dot{\mathbf{q}} -   \mathbf{f}\left(\mathbf{q}\right) \right)dt.
\end{equation}
This exponent is known as the Freidlin-Wentzell rate functional \citep{freidlin_random_2012}. Laplace's method for the asymptotic analysis of integrals states that in the limit as $\epsilon \rightarrow 0$ the integral in (\ref{eq:LDT_expectation_q}) may be approximated by the integrand evaluated at the maxima of the exponent. In other words we may approximate the pdf associated with $A_z$ as 
\begin{equation}
     \lim_{\epsilon\rightarrow 0} p_z = e^{-I(z)/\epsilon} ~\ ~\ ~\  \Leftrightarrow  ~\ ~\ ~\  \lim_{\epsilon\rightarrow 0} -\epsilon \log p_z(z) = I(z)
\end{equation}
where $I(z)$ is known as the rate function which is defined as the infimum of the action functional
\begin{equation}\label{eq:rate_fun}
    I(z) = S(\mathbf{q}^*(t)).
\end{equation}
The minimizer of this action functional $\mathbf{q}^*(t)$ is known as the \textit{instanton} 
\begin{equation}\label{eq:argmin}
    \mathbf{q}^* \equiv  \underset{\mathbf{q} \in A_z}{\mathrm{argmin}} ~\  S(\mathbf{q}).
\end{equation} 
This is known as the Freidlin-Wentzell (FW) Theorem \citep{freidlin_random_2012}. In plain English, the FW theorem states that in the limit of weak forcing the total probability of a rare event (\ref{eq:event}) occurring is dominated by the probability of the single \textit{most likely} path to that event. Furthermore, the FW theorem provides a framework for calculating that \textit{most likely} pathway. Specifically, (\ref{eq:argmin}) constitutes a constrained variational problem which may be solved by defining the Lagrangian
\begin{equation}\label{eq:lagrangian}
    \mathcal{L}(\mathbf{q},\dot{\mathbf{q}}) = \frac{1}{2}\left( \dot{\mathbf{q}} -   \mathbf{f}\left(\mathbf{q}\right) \right)^T\boldsymbol{\Sigma}^{-1} \left( \dot{\mathbf{q}} -   \mathbf{f}\left(\mathbf{q}\right) \right) - \boldsymbol{\lambda}^T  \mathbf{g}(\mathbf{q};z)  
\end{equation}
where the constraint is enforced through the introduction of (potentially a vector of) Lagrange multipliers $\boldsymbol{\lambda}$. The problem of finding the instanton thus reduces to the solution of the Euler-Lagrange equations
\begin{equation}\label{eq:EL_general}
    \frac{\delta \mathcal{L}}{\delta \mathbf{q}} = \frac{\partial \mathcal{L}}{\partial \mathbf{q}} - \frac{\partial}{\partial t} \frac{\partial \mathcal{L}}{\partial \dot{\mathbf{q}}} = 0 
\end{equation}
However, the Euler-Lagrange equations (\ref{eq:EL_general}) are second order in time and are thus cumbersome to solve when formulated as an initial value problem. To this end, one may perform a Legendre Transformation  $\left[\mathbf{q},\dot{\mathbf{q}}\right] \rightarrow \left[\mathbf{q},\mathbf{p}\right]$ and define the associated Hamiltonian
\begin{equation}
    \mathcal{H}(\mathbf{q,\mathbf{p)}} \equiv \mathbf{p} ^T\dot{\mathbf{q}} - \mathcal{L}(\mathbf{q},\dot{\mathbf{q}}).
\end{equation}
where 
\begin{equation}\label{eq:momenta}
    \mathbf{p} \equiv \frac{\partial \mathcal{L}}{\partial \dot{\mathbf{q}}}
\end{equation}
is known as the conjugate momentum \citep{hamilton_xv_1834,hamilton_vii_1835}.
The dynamical equations governing $\mathbf{q}(t)$ and $\mathbf{p}(t)$
are known as Hamilton's equations and are given by
\begin{equation}
    \frac{\partial \mathbf{q}}{\partial t} = \frac{\partial \mathcal{H}}{\partial \mathbf{p}}, ~\ ~\ ~\ ~\ ~\  \frac{\partial \mathbf{p}}{\partial t} = -\frac{\partial \mathcal{H}}{\partial \mathbf{q}}.
\end{equation}
In the context of forced dynamical systems the conjugate momentum $\mathbf{p}$ represents the optimal realization of the forcing $\eta$ which leads to the instanton. The solutions to either the Euler-Lagrange or Hamilton's equations are referred to as \textit{Instantons} \citep{falkovich_instantons_1996} and have been computed for a range of systems including turbulent flows \citep{grafke_instanton_2015,grafke_numerical_2019,alqahtani_extreme_2022, Rolland2024, SchorleppInstantonGas2025, SchorleppRosenhausFalkovich2026}. 
An excellent review of the numerical implementation of these strategies can be found in \citet{grafke_instanton_2015} and \citet{grafke_numerical_2019}. 


%% file: canon_modes.tex
\section{Canonical Modes}\label{sec:can_modes}
We now embark on deriving the key result of this work. Consider the special case of a stochastically forced linear system 
\begin{equation}\label{eq:instanton_sys}
    \dot{\mathbf{q}} - \mathbf{L}\mathbf{q} = \sqrt{\epsilon} \boldsymbol{\eta}
\end{equation}
where 
\begin{equation}
    \mathbf{L} \equiv \frac{\partial \mathbf{f}(\mathbf{q})}{\partial \mathbf{q}}\Bigg{|}_{\mathbf{q=0}}.
\end{equation}
We assume that in general $ \mathbf{L}= \mathbf{L}(t)$ but to simplify the following expressions we assume the random forcing to be delta correlated $E[\boldsymbol{\eta}\left(t_1\right)\boldsymbol{\eta}\left(t_2\right)] = \boldsymbol{\delta}(t_1,t_2 )$, and the parameter $\epsilon$ is assumed to be small. According to the theory described in \S \ref{sec:LDT} identifying the most likely structure of the fluctuation induced by the forcing in the limit of $\epsilon \rightarrow 0$ requires minimizing the action
\begin{equation}\label{eq:instanton_lagrangian0}
    S\left(\boldsymbol{\psi},\dot{\boldsymbol{\psi}}\right) =\int_0^T\|\dot{\boldsymbol{\psi}} - \mathbf{L}\boldsymbol{\psi}   \|^2dt
\end{equation}
subject to the relevant constraints.\footnote{Note that this is the same functional used to derive resolvent modes \citep{barthel_variational_2022} and OTD modes \citep{babaee_minimization_2016}.} The linearity of the dynamics implies the existence of modal solutions. Therefore we seek an orthonormal set of $r$ modes $\boldsymbol{\Psi}= [\boldsymbol{\psi}_1(t), \boldsymbol{\psi}_2(t),...\boldsymbol{\psi}_r(t)]$  which span this \textit{most-probable} subspace. The Freidlin-Wentzell rate function to be minimized for the $r-$dimensional subspace is 
\begin{equation} \label{eq:canon_rate_fun}
    S\left(\boldsymbol{\psi},\dot{\boldsymbol{\psi}}\right) = \int_0^T\sum_{j=1}^r \|\dot{\boldsymbol{\psi}}_j - \mathbf{L}\boldsymbol{\psi}_j   \|_\mathbf{W}^2dt
\end{equation}
where the norm $\|q\|^2_\mathbf{W} \equiv q^H \mathbf{W} q$ with $\mathbf{W}$ being the appropriate quadrature weighting matrix. Here $\psi_j \in \mathbb{C}^{ n \times 1}$ is the $j^{th}$ canonical mode, $n$ is the number of spatial grid points times the number of variables, and $\mathbf{L}$ is the -- generally time varying -- linear operator  $\mathbf{L} = \mathbf{L}(t) \in \mathbb{C}^{ n \times  n}$.\footnote{We conduct the following derivation in the space of discrete functions to simplify notation, and guide the interested reader in the practical implementation of these ideas -- which is inevitably discrete. An analysis in the space of continuous functions leads to the same result.}

\begin{figure}
    \centering
    \includegraphics[width=0.995\linewidth]{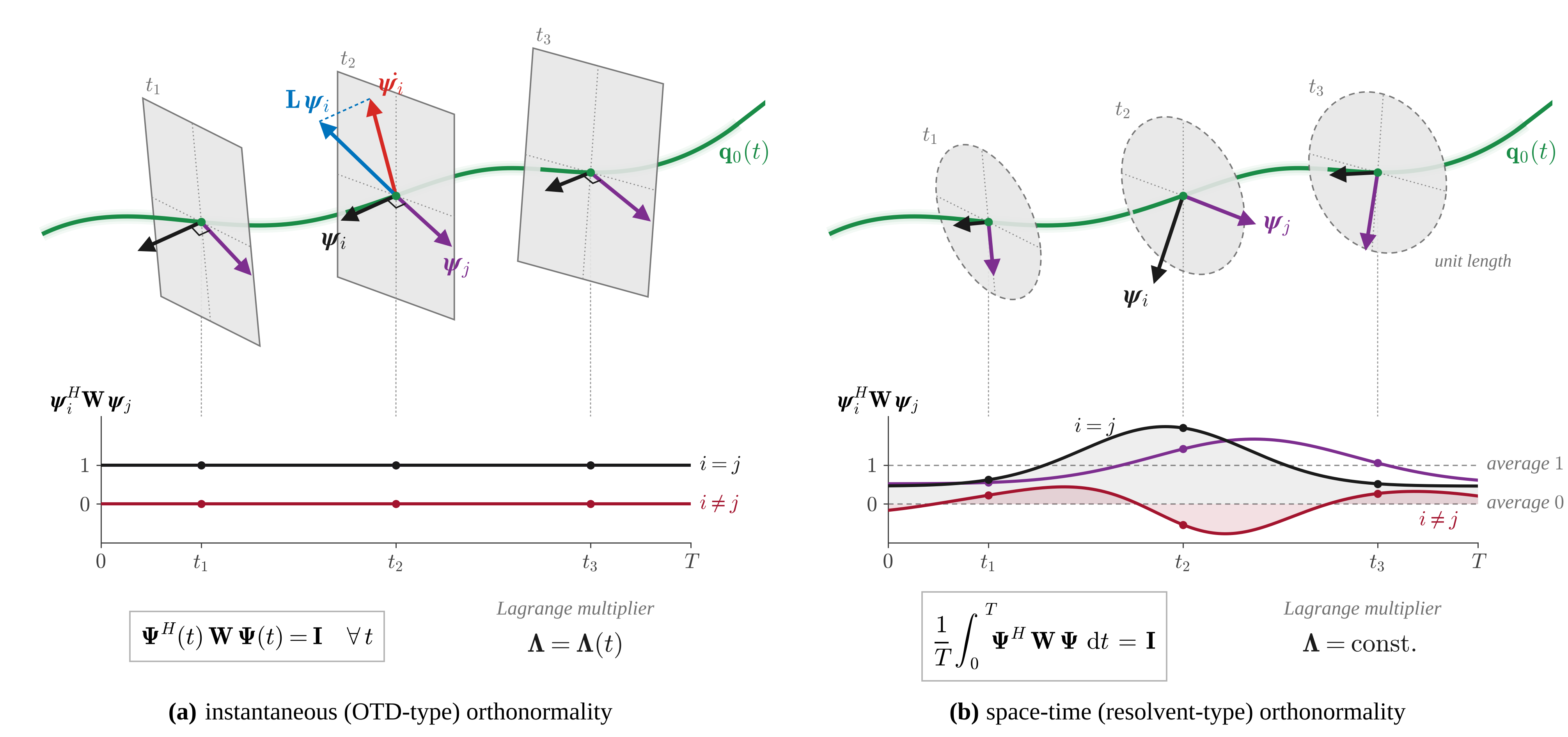}
    \caption{Illustration of space-time (resolvent type) and instantaneous (OTD type) orthonormality.}
    \label{fig:orthonormality_diagram}
\end{figure}

Two types of orthonormality may be considered. First we might be interested in solutions which are orthonormal over a fixed time window: $t \in [0,T]$, that is to say we seek modes satisfying
\begin{equation}\label{eq:ortho_con_ra}
    \frac{1}{T}\int_0^T\boldsymbol{\psi}_i^H(t) \mathbf{W} \boldsymbol{\psi}_j(t)dt = \delta_{ij} ~\ \forall i,j
\end{equation}
where $\mathbf{x}^H \equiv {\mathbf{x}^*}^T$ denotes the conjugate transpose. We refer to this type of orthonormality as \textit{space-time} or \textit{resolvent-type} orthonormality as it is the type considered in temporal formulations of resolvent analysis \citep{ballouz_wavelet-based_2024,lopez-doriga_sparse_2024,ballouz_transient_2025}. Modes satisfying this type of orthonormality represent structures which are coherent over a fixed time horizon. Alternatively, we might desire that the modes are instantaneously spatially orthonormal at all times. In other words \begin{equation}\label{eq:ortho_con_otd}
    \boldsymbol{\psi}_i^H(t) \mathbf{W} \boldsymbol{\psi}_j(t) = \delta_{ij} ~\ \forall t,i,j.
\end{equation}
We refer to this type of orthonormality as \textit{instantaneous} or \textit{OTD-type} orthonormality -- consistent with the optimally time dependent (OTD) framework \citep{babaee_minimization_2016,babaee_reduced-order_2017,blanchard_analytical_2019}. Such a basis represents a set of persistent structures defining a manifold evolving in time -- also referred to as a Stiefel manifold \citep{hairer_geometric_2006}. The two types of orthonormality are illustrated in figure \ref{fig:orthonormality_diagram}. Note that in the frequency domain both types of orthonormality are equivalent due to the orthogonality of the harmonic basis $e^{i\omega t}$. 

Both types of orthonormality may be enforced using a matrix of Lagrange multipliers $\lambda_{ij}$ and both result in the same Lagrangian
\begin{equation} \label{eq:canon_lag}
    \mathcal{L}\left(\boldsymbol{\psi},\dot{\boldsymbol{\psi}}\right) = \left(\dot{\boldsymbol{\psi}}_j - \mathbf{L}\boldsymbol{\psi}_j \right)^H \mathbf{W} \left(\dot{\boldsymbol{\psi}}_j - \mathbf{L}\boldsymbol{\psi}_j \right) - 2\operatorname{Re}\left(\lambda_{mn}\boldsymbol{\psi}_m^H \mathbf{W}\boldsymbol{\psi}_n\right)
\end{equation}
where summation over repeated indices is implied and $\operatorname{Re}()$ denotes the real part of a complex number. The only difference is that for the space-time orthonormality $\lambda_{ij}$ is a constant -- since there is only one integral constraint -- while for the instantaneous orthonormality $\lambda_{ij} = \lambda_{ij}(t)$ is a function of time, as the constraint must be enforced at each instant individually.

We now compute the Hamiltonian associated with (\ref{eq:canon_lag}) by first defining the conjugate momenta 
\begin{align}\label{eq:phi}
    \boldsymbol{\phi}_j &\equiv \frac{\partial \mathcal{L}}{\partial \dot{\boldsymbol{\psi}}^*_j} = \mathbf{W} \left(\dot{\boldsymbol{\psi}}_j - \mathbf{L}\boldsymbol{\psi}_j \right) \\ 
    \boldsymbol{\phi}^*_j &\equiv \frac{\partial \mathcal{L}}{\partial \dot{\boldsymbol{\psi}}_j} = \mathbf{W} \left(\dot{\boldsymbol{\psi}}^*_j - \mathbf{L}^*\boldsymbol{\psi}^*_j \right)
\end{align}
where $\boldsymbol{\psi}_j$ and its conjugate $\boldsymbol{\psi}^*_j$ are treated as independent variables \citep{wirtinger_zur_1927} and we use the fact that $\frac{\partial}{\partial \mathbf{x}}\left(\mathbf{y}^T \mathbf{M} \mathbf{x}\right) = \mathbf{M}^T \mathbf{y}$. The Hamiltonian is then defined as 
\begin{equation}
    \mathcal{H}\left(\boldsymbol{\psi},\boldsymbol{\phi} \right) \equiv  \boldsymbol{\phi}_j^H\dot{\boldsymbol{\psi}}_j + \dot{\boldsymbol{\psi}}_j^H\boldsymbol{\phi}_j -\mathcal{L}\left(\boldsymbol{\psi},\dot{\boldsymbol{\psi}}\right),
\end{equation}
which may be written in terms of $\boldsymbol{\psi}_j, \boldsymbol{\phi}_j$ using (\ref{eq:canon_lag}) and (\ref{eq:phi})
\begin{align}
    \mathcal{H}\left(\boldsymbol{\psi},\boldsymbol{\phi} \right) &=  \boldsymbol{\phi}_j^H
    \left(\mathbf{L}\boldsymbol{\psi}_j + \mathbf{W}^{-1}\boldsymbol{\phi}_j\right) 
    + \left(\mathbf{L}\boldsymbol{\psi}_j + \mathbf{W}^{-1}\boldsymbol{\phi}_j\right)^H\boldsymbol{\phi}_j -\boldsymbol{\phi}_j^H \mathbf{W}^{-1} \boldsymbol{\phi}_j + 2\operatorname{Re}\left(\lambda_{mn}\boldsymbol{\psi}_m^H \mathbf{W}\boldsymbol{\psi}_n\right) \\
    \mathcal{H}\left(\boldsymbol{\psi},\boldsymbol{\phi} \right) &= 2\boldsymbol{\phi}_j^H \mathbf{W}^{-1} \boldsymbol{\phi}_j + \boldsymbol{\phi}^H_j\mathbf{L}\boldsymbol{\psi}_j
    + \boldsymbol{\psi}^H_j\mathbf{L}^H\boldsymbol{\phi}_j   
    - \boldsymbol{\phi}_j^H \mathbf{W}^{-1} \boldsymbol{\phi}_j + 2\operatorname{Re}\left(\lambda_{mn}\boldsymbol{\psi}_m^H \mathbf{W}\boldsymbol{\psi}_n\right) \\ 
    \mathcal{H}\left(\boldsymbol{\psi},\boldsymbol{\phi} \right) &= \boldsymbol{\phi}_j^H \mathbf{W}^{-1} \boldsymbol{\phi}_j + \boldsymbol{\phi}^H_j\mathbf{L}\boldsymbol{\psi}_j
    + \boldsymbol{\psi}^H_j\mathbf{L}^H\boldsymbol{\phi}_j   
    + 2\operatorname{Re}\left(\lambda_{mn}\boldsymbol{\psi}_m^H \mathbf{W}\boldsymbol{\psi}_n\right).
\end{align}
The final expression for the canonical mode Hamiltonian is 
\begin{equation}\label{eq:canon_ham}
    \mathcal{H}\left(\boldsymbol{\psi},\boldsymbol{\phi} \right) = \boldsymbol{\phi}_j^H \mathbf{W}^{-1} \boldsymbol{\phi}_j + \boldsymbol{\phi}^H_j\mathbf{L}\boldsymbol{\psi}_j
    + \boldsymbol{\psi}^H_j\mathbf{L}^H\boldsymbol{\phi}_j   
    + \lambda_{mn}\boldsymbol{\psi}_m^H \mathbf{W}\boldsymbol{\psi}_n+ \lambda^*_{mn}\boldsymbol{\psi}_m^T \mathbf{W}\boldsymbol{\psi}_n^*
\end{equation}
where we have expanded the Lagrange multiplier term for clarity.
From here we may derive Hamilton's canonical equations governing the dynamics of $\boldsymbol{\psi}_j$ and $\boldsymbol{\phi}_j$ which are defined as 
\begin{equation} \label{eq:hamiltons_eq}
    \frac{\partial\boldsymbol{\psi}_j}{\partial t}\equiv \frac{\partial\mathcal{H}}{\partial \boldsymbol{\phi}^*_j}, ~\ ~\ \frac{\partial\boldsymbol{\phi}_j}{\partial t}\equiv -\frac{\partial\mathcal{H}}{\partial \boldsymbol{\psi}^*_j}.
\end{equation}
Applying the partial derivatives in (\ref{eq:hamiltons_eq}) to the Hamiltonian (\ref{eq:canon_ham}) gives 
\begin{align}\label{eq:dqdt}
    \frac{\partial\boldsymbol{\psi}_j}{\partial t} &= \mathbf{L}\boldsymbol{\psi}_j +\mathbf{W}^{-1}\boldsymbol{\phi}_j
\end{align}
which we note may also be inferred directly from (\ref{eq:phi}) and
\begin{align}
    \frac{\partial\boldsymbol{\phi}_j}{\partial t} &= -\mathbf{L}^H\boldsymbol{\phi}_j - \lambda_{jn}\mathbf{W}\boldsymbol{\psi}_n - \lambda_{mj}^*\mathbf{W}\boldsymbol{\psi}_m \\
    \frac{\partial\boldsymbol{\phi}_j}{\partial t} &= -\mathbf{L}^H\boldsymbol{\phi}_j - \left(\lambda_{jn}+ \lambda_{nj}^*\right)\mathbf{W}\boldsymbol{\psi}_n\\
    \frac{\partial\boldsymbol{\phi}_j}{\partial t} &= -\mathbf{L}^H\boldsymbol{\phi}_j - \mathbf{W}\boldsymbol{\psi}_n \tilde{\lambda}_{nj}\label{eq:dpdt}
\end{align}
where in the final line $\tilde{\lambda}_{nj} \equiv \left(\lambda_{jn}+ \lambda_{n,j}^*\right)$. Moving forward we drop the tilde for notational simplicity. Note that the equations governing $\boldsymbol{\psi}^*_j$ and $\boldsymbol{\phi}^*_j$ are simply the conjugates of (\ref{eq:dqdt}) and (\ref{eq:dpdt}) so we do not repeat them here. Writing both equations in matrix form we arrive at the general form of what we refer to as the \textit{canonical equations}
\begin{align}
     \frac{\partial\boldsymbol{\Psi}}{\partial t} &= \mathbf{L}\boldsymbol{\Psi} +\mathbf{W}^{-1}\boldsymbol{\Phi}
     \label{eq:dqdt_mat_0} \\
    \frac{\partial\boldsymbol{\Phi}}{\partial t} &= -\mathbf{L}^H\boldsymbol{\Phi} - \mathbf{W}\boldsymbol{\Psi}\boldsymbol{\Lambda}
    \label{eq:dpdt_mat_0}
\end{align}
where $\boldsymbol{\Psi}$ and $\boldsymbol{\Phi}$ are known as the canonical \textit{response} and \textit{forcing} modes respectively. 


%% file: canon_modes_otd.tex
\section{Instantaneous (OTD Type) Canonical Modes}\label{sec:can_modes_otd}
In the case of instantaneous orthonormality the constraint is independent of the time interval and the matrix of -- now time varying -- Lagrange multipliers $\lambda_{mn}(t)$ may be solved for explicitly. We first differentiate (\ref{eq:ortho_con_otd}) 
\begin{align}
    \frac{\partial}{\partial t} \left( \boldsymbol{\psi}_i^H\mathbf{W}\boldsymbol{\psi}_j \right) &=  \frac{\partial}{\partial t} \left( \delta_{ij} \right) = 0 \\
    \dot{\boldsymbol{\psi}}_i^H\mathbf{W}\boldsymbol{\psi}_j + \boldsymbol{\psi}^H_i\mathbf{W} \dot{\boldsymbol{\psi}}_j &= 0 \\
    \boldsymbol{\psi}^H_i\mathbf{W} \dot{\boldsymbol{\psi}}_j &= -\dot{\boldsymbol{\psi}}_i^H\mathbf{W}\boldsymbol{\psi}_j \\
     \boldsymbol{\psi}^H_i\mathbf{W} \dot{\boldsymbol{\psi}}_j &= -\left(\boldsymbol{\psi}^H_j\mathbf{W}\dot{\boldsymbol{\psi}}_i \right)^*.
\end{align}
From which we deduce that (\ref{eq:ortho_con_otd}) implies
\begin{equation}\label{eq:gauge}
    \boldsymbol{\psi}^H_i\mathbf{W} \dot{\boldsymbol{\psi}}_j = A_{ij} = -A_{ji}^*
\end{equation}
where $\mathbf{A}$ is any arbitrary skew Hermitian matrix. This gauge invariance was also noted in the context of optimally time dependent (OTD) modes \cite{babaee_minimization_2016}. Using (\ref{eq:dqdt}) and (\ref{eq:gauge}) leads us to the relationship 
\begin{align}
    \boldsymbol{\psi}_i^H\mathbf{W}\frac{\partial\boldsymbol{\psi}_j}{\partial t} &=\boldsymbol{\psi}_i^H\mathbf{W}\mathbf{L}\boldsymbol{\psi}_j  + \boldsymbol{\psi}_i^H\boldsymbol{\phi}_j\\
     \boldsymbol{\psi}_i^H\boldsymbol{\phi}_j &= \boldsymbol{\psi}_i^H\mathbf{W}\frac{\partial\boldsymbol{\psi}_j}{\partial t} - \boldsymbol{\psi}_i^H\mathbf{W}\mathbf{L}\boldsymbol{\psi}_j \\
     \boldsymbol{\psi}_i^H\boldsymbol{\phi}_j &= A_{ij}- \boldsymbol{\psi}_i^H\mathbf{W}\mathbf{L}\boldsymbol{\psi}_j.
\end{align}
Differentiating in time again leads then to 
\begin{align}\label{eq:dqp}
      \frac{\partial}{\partial t} \left(\boldsymbol{\psi}_i^H\boldsymbol{\phi}_j\right) &= \dot{A}_{ij} - \frac{\partial}{\partial t}\left(\boldsymbol{\psi}_i^H\mathbf{W}\mathbf{L}\boldsymbol{\psi}_j \right).
\end{align}
Now to acquire a second relationship which will allow us to eliminate the left hand side of (\ref{eq:dqp}) we consider the definition thereof in terms of the chain rule.
\begin{align}
    \frac{\partial}{\partial t} \left(\boldsymbol{\psi}_i^H\boldsymbol{\phi}_j\right) &= \boldsymbol{\psi}_i^H\frac{\partial\boldsymbol{\phi}_j}{\partial t} + \frac{\partial\boldsymbol{\psi}^H_i}{\partial t}\boldsymbol{\phi}_j \\
    \frac{\partial}{\partial t} \left(\boldsymbol{\psi}_i^H\boldsymbol{\phi}_j\right) &= \boldsymbol{\psi}_i^H\left(-\mathbf{L}^H\boldsymbol{\phi}_j - \mathbf{W}\boldsymbol{\psi}_n\lambda_{nj}   \right) + \left( \mathbf{L}\boldsymbol{\psi}_i +\mathbf{W}^{-1}\boldsymbol{\phi}_i\right)^H\boldsymbol{\phi}_j\\
    \frac{\partial}{\partial t} \left(\boldsymbol{\psi}_i^H\boldsymbol{\phi}_j\right) &= -\boldsymbol{\psi}_i^H\mathbf{L}^H\boldsymbol{\phi}_j - \boldsymbol{\psi}_i^H \mathbf{W}\boldsymbol{\psi}_n\lambda_{nj} + \boldsymbol{\psi}_i^H\mathbf{L}^H\boldsymbol{\phi}_j+ \boldsymbol{\phi}_i^H \mathbf{W}^{-1}\boldsymbol{\phi}_j\\
    \frac{\partial}{\partial t} \left(\boldsymbol{\psi}_i^H\boldsymbol{\phi}_j\right) &= -\lambda_{ij} + \boldsymbol{\phi}_i^H \mathbf{W}^{-1}\boldsymbol{\phi}_j
\end{align}
Which when combined with (\ref{eq:dqp}) gives
\begin{align}
    \dot{A}_{ij} - \frac{\partial}{\partial t}\left(\boldsymbol{\psi}_i^H\mathbf{W}\mathbf{L}\boldsymbol{\psi}_j \right) &= -\lambda_{ij} + \boldsymbol{\phi}_i^H \mathbf{W}^{-1}\boldsymbol{\phi}_j.
\end{align}
This can readily be rearranged to solve for $\lambda_{ij}$
\begin{equation}
    \lambda_{ij} = \boldsymbol{\phi}_i^H \mathbf{W}^{-1}\boldsymbol{\phi}_j + \frac{\partial}{\partial t}\left(\boldsymbol{\psi}_i^H\mathbf{W}\mathbf{L}\boldsymbol{\psi}_j \right)-\dot{A}_{ij}.
\end{equation}
We can then write down the final system of equations governing the evolution of the canonical modes
\begin{align}
    \frac{\partial\boldsymbol{\psi}_j}{\partial t} &= \mathbf{L}\boldsymbol{\psi}_j +\mathbf{W}^{-1}\boldsymbol{\phi}_j \\
    \frac{\partial\boldsymbol{\phi}_j}{\partial t} &= -\mathbf{L}^H\boldsymbol{\phi}_j - \mathbf{W}\boldsymbol{\psi}_n\lambda_{nj} \\
    \lambda_{ij} &= \boldsymbol{\phi}_i^H \mathbf{W}^{-1}\boldsymbol{\phi}_j + \frac{\partial}{\partial t}\left(\boldsymbol{\psi}_i^H\mathbf{W}\mathbf{L}\boldsymbol{\psi}_j \right)-\dot{A}_{ij}.
\end{align}
Equivalently we can write in matrix form
\begin{align}
     \frac{\partial\boldsymbol{\Psi}}{\partial t} &= \mathbf{L}\boldsymbol{\Psi} +\mathbf{W}^{-1}\boldsymbol{\Phi}
     \label{eq:dqdt_mat} \\
    \frac{\partial\boldsymbol{\Phi}}{\partial t} &= -\mathbf{L}^H\boldsymbol{\Phi} - \mathbf{W}\boldsymbol{\Psi}\boldsymbol{\Lambda}
    \label{eq:dpdt_mat}\\
    \boldsymbol{\Lambda} &= \boldsymbol{\Phi}^H \mathbf{W}^{-1}\boldsymbol{\Phi} + \frac{\partial}{\partial t}\left(\boldsymbol{\Psi}^H\mathbf{W}\mathbf{L}\boldsymbol{\Psi} \right)-\dot{\mathbf{A}}. 
    \label{eq:lambda_mat}
\end{align}
We refer to the Hamiltonian system (\ref{eq:dqdt_mat}), (\ref{eq:dpdt_mat}), and (\ref{eq:lambda_mat}) as the \textit{instantaneous} canonical equations, and to its solutions as \textit{instantaneous} canonical modes. \footnote{We also remind the reader that by Liouville's theorem a Hamiltonian system such as this has no asymptotically stable solutions.} To the author's knowledge this equation in its current form has not been described elsewhere in the literature. In general solutions to these equations are challenging to compute for arbitrary initial conditions $\boldsymbol{\Psi}_0, \boldsymbol{\Phi}_0 $. The instability of $-\mathbf{L}^H$ in (\ref{eq:dpdt_mat}) means that for large matrices even numerical round-off error explodes over just 1 or 2 time steps. We include detailed derivations of all quantities (e.g. Jacobians)  the reader might find useful for numerical implementation in appendix \ref{app:implementation}. A manuscript describing several numerical strategies for addressing this instability is forthcoming.

\subsection{Connection to Resolvent Modes}\label{sec:canon_to_ra}
We now demonstrate that the instantaneously orthonormal canonical modes defined by (\ref{eq:dqdt_mat}), (\ref{eq:dpdt_mat}) and (\ref{eq:lambda_mat}) admit traveling wave (and equilibrium) solutions which correspond to resolvent modes. For simplicity we consider the case of constant $\mathbf{L}$. We then make the ansatz $\boldsymbol{\Psi}(t)=\hat{\boldsymbol{\Psi}}e^{i\omega t}$ and $\boldsymbol{\Phi}(t)=\hat{\boldsymbol{\Phi}}e^{i\omega t}$  .
Under this transformation (\ref{eq:dqdt_mat}), (\ref{eq:dpdt_mat}) and (\ref{eq:lambda_mat}) become
\begin{align}
     i\omega\boldsymbol{\Psi} &= \mathbf{L}\boldsymbol{\Psi} +\mathbf{W}^{-1}\boldsymbol{\Phi}
     \\
     i\omega\boldsymbol{\Phi} &= -\mathbf{L}^H\boldsymbol{\Phi} - \mathbf{W}\boldsymbol{\Psi}\boldsymbol{\Lambda}
\end{align}
with the Lagrange multiplier simplifying as follows
\begin{align}
    \boldsymbol{\Lambda} &= \boldsymbol{\Phi}^H \mathbf{W}^{-1}\boldsymbol{\Phi} + \frac{\partial}{\partial t}\left(\boldsymbol{\Psi}^H\mathbf{W}\mathbf{L}\boldsymbol{\Psi} \right) - \dot{\mathbf{A}}
    \\
    \boldsymbol{\Lambda} &= \boldsymbol{\Phi}^H \mathbf{W}^{-1}\boldsymbol{\Phi}  =const.
\end{align}
Note that the second and third terms drop out since under the traveling wave ansatz neither $\left(\boldsymbol{\Psi}^H\mathbf{W}\mathbf{L}\boldsymbol{\Psi} \right)$ nor $\mathbf{A} = \boldsymbol{\Psi}^H\mathbf{W}\dot{\boldsymbol{\Psi}}= i\omega \mathbf{I}$ is a function of time.
Together these give the Euler-Lagrange equations
\begin{align}
      \left(\mathbf{L}-i\omega\mathbf{I}\right)^H\mathbf{W}\left(\mathbf{L}-i\omega\mathbf{I}\right)\boldsymbol{\Psi} &=\mathbf{W}\boldsymbol{\Psi} \boldsymbol{\Lambda}
\end{align}
This is the Eigenvalue problem whose solutions  correspond to resolvent modes  \citep{barthel_variational_2022}. 

\subsection{Connection to OTD Modes}\label{sec:canon_to_otd}
We will now demonstrate the connection between canonical modes and OTD modes. Consider a decomposition of the adjoint momentum $\boldsymbol{\Phi}$ into a component in the span of the response $\boldsymbol{\Psi}$ and one in the orthogonal complement
\begin{align}
    \boldsymbol{\Phi}= \mathbf{W}\boldsymbol{\Psi}\mathbf{X} + \boldsymbol{\Phi}_{\perp}
\end{align}
where by construction $\boldsymbol{\Psi}^H\boldsymbol{\Phi}_{\perp} = \mathbf{0}$. Projection onto $\boldsymbol{\Psi}$ reveals $\mathbf{X}=\boldsymbol{\Psi}^H\boldsymbol{\Phi}$ implying that
\begin{align}\label{eq:phi_decomp}
    \boldsymbol{\Phi}= \mathbf{W}\boldsymbol{\Psi}\left(\boldsymbol{\Psi}^H\boldsymbol{\Phi}\right) + \boldsymbol{\Phi}_{\perp}. 
\end{align}
For notational convenience, let us define 
\begin{equation}\label{eq:gamma_def}
    \boldsymbol{\Gamma}\equiv \boldsymbol{\Psi}^H\boldsymbol{\Phi}.
\end{equation}
Projecting (\ref{eq:dqdt_mat}) onto $\boldsymbol{\Psi}$ and using (\ref{eq:gauge}) gives
\begin{align}
    \boldsymbol{\Psi}^H\boldsymbol{\Phi} &= \mathbf{A}- \boldsymbol{\Psi}^H\mathbf{W}\mathbf{L}\boldsymbol{\Psi}
    \\
    \boldsymbol{\Gamma} &= \mathbf{A}- \boldsymbol{\Psi}^H\mathbf{W}\mathbf{L}\boldsymbol{\Psi}\label{eq:gamma_gauge}
\end{align}
where $\mathbf{A}=-\mathbf{A}^H$ is the skew-Hermitian gauge matrix. Now we can substitute (\ref{eq:phi_decomp}) into (\ref{eq:dqdt_mat}) and use (\ref{eq:gamma_gauge}) to write
\begin{align}
    \frac{\partial\boldsymbol{\Psi}}{\partial t} &= \mathbf{L}\boldsymbol{\Psi} +\mathbf{W}^{-1}\boldsymbol{\Phi}
    \\
    \frac{\partial\boldsymbol{\Psi}}{\partial t} &= \mathbf{L}\boldsymbol{\Psi} +\mathbf{W}^{-1}\left( \mathbf{W}\boldsymbol{\Psi}\left(\boldsymbol{\Psi}^H\boldsymbol{\Phi}\right) + \boldsymbol{\Phi}_{\perp} \right)
    \\
    \frac{\partial\boldsymbol{\Psi}}{\partial t} &= \mathbf{L}\boldsymbol{\Psi} +\mathbf{W}^{-1}\left( \mathbf{W}\boldsymbol{\Psi}\left(\mathbf{A}- \boldsymbol{\Psi}^H\mathbf{W}\mathbf{L}\boldsymbol{\Psi}\right) + \boldsymbol{\Phi}_{\perp} \right)
    \\
    \frac{\partial\boldsymbol{\Psi}}{\partial t} &= \mathbf{L}\boldsymbol{\Psi}  - \boldsymbol{\Psi}\left( \boldsymbol{\Psi}^H\mathbf{W}\mathbf{L}\boldsymbol{\Psi}-\mathbf{A}\right) + \mathbf{W}^{-1}\boldsymbol{\Phi}_{\perp}\label{eq:dqdt_fotd}
\end{align}
which we recognize as the forced OTD equation. Setting $\boldsymbol{\Phi}_{\perp} = \mathbf{0}$ recovers the standard OTD equation from \citet{babaee_minimization_2016}
\begin{align}
    \frac{\partial\boldsymbol{\Psi}}{\partial t} &= \mathbf{L}\boldsymbol{\Psi}  - \boldsymbol{\Psi}\left( \boldsymbol{\Psi}^H\mathbf{W}\mathbf{L}\boldsymbol{\Psi}-\mathbf{A}\right).
\end{align}
Thus we see that OTD modes correspond to canonical modes whose adjoint momentum has been restricted to live in the span of the response.
\subsubsection{Connection to f-OTD}
In their recent work \citet{AmiriMargavi2024} observed without proof that under harmonic forcing f-OTD modes converge to resolvent modes. While we provide no formal proof, we show that the bridge lies in the canonical mode framework. Consider again (\ref{eq:dqdt_fotd}) and note that $\boldsymbol{\Phi}_{\perp}=\left(\mathbf{I}-\mathbf{W}\boldsymbol{\Psi}\boldsymbol{\Psi}^H\right)\boldsymbol{\Phi}$
\begin{align}
    \frac{\partial\boldsymbol{\Psi}}{\partial t} &= \mathbf{L}\boldsymbol{\Psi}  - \boldsymbol{\Psi}\left( \boldsymbol{\Psi}^H\mathbf{W}\mathbf{L}\boldsymbol{\Psi}-\mathbf{A}\right) + \mathbf{W}^{-1}\boldsymbol{\Phi}_{\perp}\label{eq:dqdt_mat_fotd_1}
    \\
     \frac{\partial\boldsymbol{\Psi}}{\partial t} &= \mathbf{L}\boldsymbol{\Psi}  - \boldsymbol{\Psi}\left( \boldsymbol{\Psi}^H\mathbf{W}\mathbf{L}\boldsymbol{\Psi}-\mathbf{A}\right) + \mathbf{W}^{-1}\left(\mathbf{I}-\mathbf{W}\boldsymbol{\Psi}\boldsymbol{\Psi}^H\right)\boldsymbol{\Phi}\label{eq:dqdt_mat_fotd_2}
\end{align}
Now let us decompose $\boldsymbol{\Phi}=\mathbf{F}\mathbf{Y}$ into a known basis $\mathbf{F}$ and undetermined coefficients $\mathbf{Y}$.
\begin{align}
       \frac{\partial\boldsymbol{\Psi}}{\partial t} &= \mathbf{L}\boldsymbol{\Psi}  - \boldsymbol{\Psi}\left( \boldsymbol{\Psi}^H\mathbf{W}\mathbf{L}\boldsymbol{\Psi}-\mathbf{A}\right) + \mathbf{W}^{-1}\left(\mathbf{I}-\mathbf{W}\boldsymbol{\Psi}\boldsymbol{\Psi}^H\right)\mathbf{F}\mathbf{Y}
\end{align}
which is exactly the f-OTD equation from \citet{AmiriMargavi2024}. 
Thus the canonical equations may be written in f-OTD form. Then applying the results of \S\ref{sec:canon_to_ra} we see that under harmonic forcing ($\mathbf{F}\sim e^{i\omega t}$) these admit traveling wave solutions whose spatial structure corresponds to resolvent modes. The connection between the canonical adjoint equation and the f-OTD forcing equations is still not certain. A more rigorous proof is the topic of ongoing work.



%% file: canon_modes_ra.tex
\section{Space-Time (Resolvent Type) Canonical Modes}\label{sec:can_modes_ra}
In the case of space-time orthonormality, the matrix of Lagrange multipliers is constant in time, however in this case there is no closed form expression, and the canonical equations are simply the eigenvalue problem 
\begin{align}
     \frac{\partial\boldsymbol{\Psi}}{\partial t} &= \mathbf{L}\boldsymbol{\Psi} +\mathbf{W}^{-1}\boldsymbol{\Phi}
     \label{eq:dqdt_mat_ra} \\
    \frac{\partial\boldsymbol{\Phi}}{\partial t} &= -\mathbf{L}^H\boldsymbol{\Phi} - \mathbf{W}\boldsymbol{\Psi}\boldsymbol{\Lambda}
    \label{eq:dpdt_mat_ra}
\end{align}
which must be solved for unknown $\boldsymbol{\Lambda}$.

\subsection{Equivalence}
We first illustrate that when subject to space-time orthonormality the solutions to the canonical equations (\ref{eq:dqdt_mat_ra}) and (\ref{eq:dpdt_mat_ra}) correspond to resolvent modes. This follows immediately from  combining (\ref{eq:dpdt_mat_ra}) and (\ref{eq:dqdt_mat_ra}) to eliminate $\boldsymbol{\Phi}$ which gives
\begin{align}
 \frac{\partial\boldsymbol{\Phi}}{\partial t}  +\mathbf{L}^H\boldsymbol{\Phi} &= - \mathbf{W}\boldsymbol{\Psi}\boldsymbol{\Lambda} \\
 \left(\frac{\partial}{\partial t}  +\mathbf{L}^H\right)\boldsymbol{\Phi} &= - \mathbf{W}\boldsymbol{\Psi}\boldsymbol{\Lambda} \\
 \left(\frac{\partial}{\partial t}  +\mathbf{L}^H\right)\mathbf{W}\left(\frac{\partial}{\partial t}-\mathbf{L} \right)\boldsymbol{\Psi} &= - \mathbf{W}\boldsymbol{\Psi}\boldsymbol{\Lambda} \\
 -\left(-\frac{\partial}{\partial t}  -\mathbf{L}^H\right)\mathbf{W}\left(\frac{\partial}{\partial t}-\mathbf{L} \right)\boldsymbol{\Psi} &= - \mathbf{W}\boldsymbol{\Psi}\boldsymbol{\Lambda} \\
 \left(\frac{\partial}{\partial t}  -\mathbf{L}\right)^{\dagger}\mathbf{W}\left(\frac{\partial}{\partial t}-\mathbf{L} \right)\boldsymbol{\Psi} &=  \mathbf{W}\boldsymbol{\Psi}\boldsymbol{\Lambda} \label{eq:canon_euler_lag}
\end{align}
where $\dagger$ denotes the adjoint operator. This is simply the corresponding Euler-Lagrange equation. The self-adjoint nature of the operator on the left hand side of (\ref{eq:canon_euler_lag}) implies that it is in fact an Eigenvalue problem and that the Lagrange multiplier matrix on the right hand side is the diagonal and positive definite matrix of Eigenvalues. This is in fact simply the variational formulation of resolvent analysis introduced by \citet{barthel_variational_2022} --  (\ref{eq:canon_euler_lag}) -- formulated here in the time domain formulation. The Euler-Lagrange equations (\ref{eq:canon_euler_lag}) permit traveling wave solutions of the form $\boldsymbol{\Psi}(t) = \boldsymbol{\Psi}e^{i \omega t}$ where the modes $\hat{\boldsymbol{\Psi}}$ are the solutions of the Eigenvalue problem
\begin{align}
    \left(\mathbf{L}-i\omega\mathbf{I}\right)^H\mathbf{W}\left(\mathbf{L}-i\omega\mathbf{I}\right)\boldsymbol{\Psi} &=\mathbf{W}\boldsymbol{\Psi} \boldsymbol{\Lambda}.
    \label{eq:canon_equilibrium_vra}
\end{align}
which as shown by \citet{barthel_variational_2022} is equivalent to the SVD of the resolvent operator \citep{mckeon_critical-layer_2010}
\begin{equation}\label{eq:canon_resolvent}
    \mathbf{H}\equiv \left(\partial_t- \mathbf{L} \right)^{-1} =  \boldsymbol{\Psi} \boldsymbol{\Sigma} \boldsymbol{\Phi}^{H}
\end{equation}
where the singular values are related to the Lagrange multipliers according to $\boldsymbol{\Sigma}=\boldsymbol{\Lambda}^{-1/2}$. This equivalence follows from the fact that if $\mathbf{H}=\mathbf{A}^{-1} = \boldsymbol{\Psi}\boldsymbol{\Sigma}\boldsymbol{\Phi} ^H$ then $\mathbf{HH}^H = \mathbf{A}^{-1}\mathbf{A}^{-H} = \boldsymbol{\Psi}\boldsymbol{\Sigma}^{2}\boldsymbol{\Psi}^H$. Taking the inverse of both sides results in $\mathbf{A}^H\mathbf{A}= \boldsymbol{\Psi}\boldsymbol{\Sigma}^{-2}\boldsymbol{\Psi}^H$ which upon right multiplication by $\boldsymbol{\Psi}$ gives $\mathbf{A} ^H\mathbf{A}\boldsymbol{\Psi}=\boldsymbol{\Psi}\boldsymbol{\Sigma}^{-2}$. This equivalence holds in both the frequency and time domain. \emph{Space-time canonical modes are in fact resolvent modes formulated as two coupled first order ODEs.}\footnote{Note that the definition of the resolvent forcing and the conjugate momenta of the canonical equations differ by a scaling factor $\boldsymbol{\Lambda}^{-1/2}$. } This first order formulation makes it a natural framework for describing temporal dynamics, and transient coherent structures. We reiterate that (\ref{eq:dqdt_mat_ra}) and (\ref{eq:dpdt_mat_ra}) are mathematically equivalent to the space-time resolvent formulation described in \citet{ballouz_wavelet-based_2024} -- they are Legendre Transformations of each other. 

\subsection{Solution}
\begin{figure}
    \centering
    \includegraphics[width=0.995\textwidth]{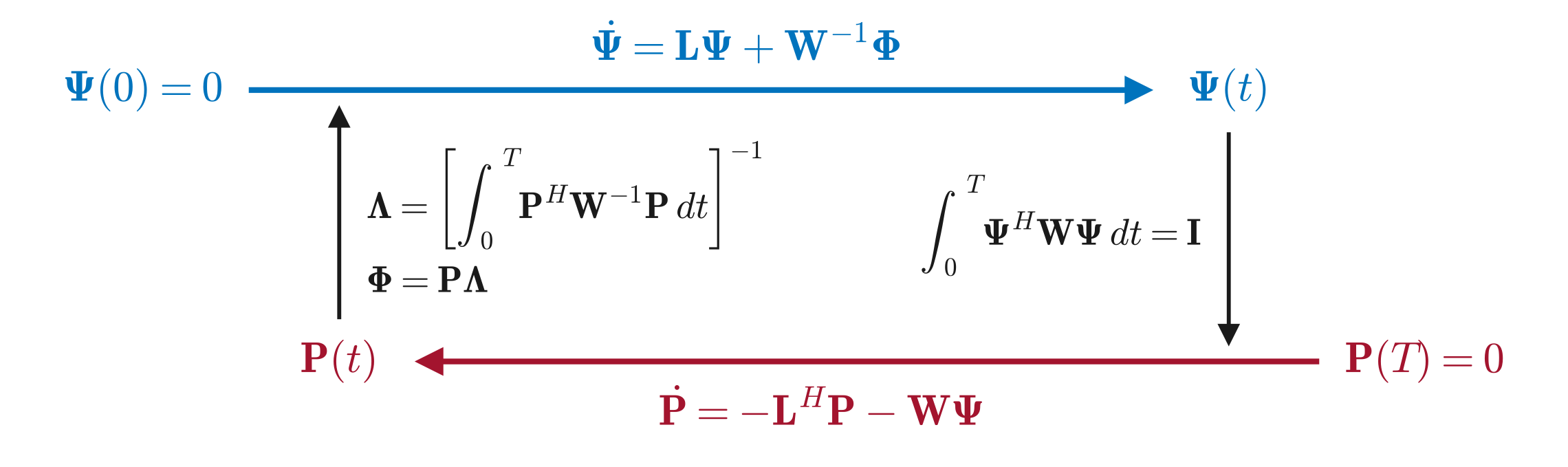}
    \caption{Chernykh-Stepanov (C-S) iteration for space-time canonical modes.}
    \label{fig:cs_iteration}
\end{figure}

Now we describe a practical method for computing temporal resolvent modes from the canonical equations. Since the system is first order it can be integrated in time and thus does not require discretizing the entire temporal domain. We iteratively solve (\ref{eq:dqdt_mat_0}) for $\boldsymbol{\Psi}$ and (\ref{eq:dpdt_mat_0}) for $\boldsymbol{\Phi}$ forwards and backwards in time. Each forward integration takes $\boldsymbol{\Phi}(t)$ as known, and each backwards solve takes $\boldsymbol{\Psi}$ as known. This approach is known as Chernykh-Stepanov (C-S) iteration \citep{chernykh_large_2001} and is widely used in the instanton literature \citep{grafke_instanton_2015,grafke_numerical_2019,SchorleppTong2023,SchorleppGrafke2026}. We employ an orthonormalized variant of the algorithm which is illustrated in figure \ref{fig:cs_iteration} and outlined in detail in algorithm \ref{alg:cs_spacetime_psi}. Note the rotation of the modes in the last step of the algorithm. The modes are only defined up to a rotation and so without loss of generality we rotate the modes such that $\boldsymbol{\Lambda}$ is diagonal -- this is always possible due to the self adjoint nature of the eigenvalue problem. Additionally, a consistent rotation is required for convergence of the algorithm. We further augment the standard C-S scheme by employing an improvement known as Anderson acceleration described in \ref{alg:anderson} to accelerate convergence \citep{walker_anderson_2011}.  The appropriate initial and terminal conditions may vary based on the application but one might take for example, 
\begin{equation}
    \boldsymbol{\Psi}(0) = \mathbf{0}, ~\ \boldsymbol{\Phi}(T) = 0
\end{equation}
describing a disturbance that starts from rest with the forcing decaying to zero at the end  of the interval. The latter is intuitive as any forcing becomes increasingly less effectual as $t\rightarrow T$. Alternatively, one might consider a time periodic mode 
\begin{equation}
    \boldsymbol{\Psi}(0) = \boldsymbol{\Psi}(T), ~\ \boldsymbol{\Phi}(0) = \boldsymbol{\Phi}(T).
\end{equation}
The latter is enforced as follows: after each forward (backward) solve the initial (terminal) condition for $\boldsymbol{\Psi}$ ($\boldsymbol{\Phi}$) is set such that the solution is periodic in time. For example, one forward sweep gives particular solution $\boldsymbol{\Psi}_{\boldsymbol{\Phi}}$ with $\boldsymbol{\Psi}_
{\boldsymbol{\Phi}}(T) = \mathbf{C}$ then we have the total solution $\boldsymbol{\Psi}(t) = e^{\mathbf{L}t}\mathbf{A} + \boldsymbol{\Psi}_{\boldsymbol{\Phi}}(t)$. We then enforce $\boldsymbol{\Psi}(T) = e^{\mathbf{L}T}\mathbf{A} + \mathbf{C} = \mathbf{A}$ which requires $\mathbf{A} = \left(\mathbf{I - e^{\mathbf{L}T}} \right)^{-1}\mathbf{C}$.

We note that \citet{Farghadan2025} also uses forward and backward solution of the harmonically forced linearized and adjoint system to estimate resolvent modes. However, their application is limited to constant $\mathbf{L}$ and thus resolvent modes defined at a fixed frequency. The framework presented here enables the computation of 3D resolvent modes about arbitrarily time varying flows of 1, 2, or 3 dimensions.  

\providecommand{\eqPsi}{\eqref{eq:dqdt_mat_0}}   
\providecommand{\eqPhi}{\eqref{eq:dpdt_mat_0}}   

\begin{algorithm}[t]
\DontPrintSemicolon\LinesNumbered\SetAlgoNoLine\SetAlgoNoEnd
\SetInd{0.6em}{0.9em}\SetNlSkip{0.9em}\SetAlgoInsideSkip{smallskip}
\SetKwInput{Input}{Input}\SetKwInput{Output}{Output}
\SetKwComment{tcr}{$\triangleright$ }{}
\SetCommentSty{textnormal}\SetArgSty{textnormal}
\caption{Orthonormalized Chernykh--Stepanov iteration}
\label{alg:cs_spacetime_psi}
\Input{$\mathbf{L}(t)$, $\mathbf{W}$, rank $r$, interval $[t_0,t_1]$, relaxation $\eta\in(0,1]$, tolerance TOL}
\Output{$\boldsymbol{\Psi}(t)$, $\boldsymbol{\Phi}(t)$, $\boldsymbol{\Lambda}=\mathrm{diag}(\sigma_1^{-2},\dots,\sigma_r^{-2})$}
\BlankLine
$\boldsymbol{\Phi}\leftarrow$ random, $\;\boldsymbol{\Psi}\leftarrow\mathbf{0}$\;
\For{$k=0,1,2,\dots$}{
  $\partial_t\tilde{\boldsymbol{\Psi}}=\mathbf{L}\tilde{\boldsymbol{\Psi}}+\mathbf{W}^{-1}\boldsymbol{\Phi},\quad \tilde{\boldsymbol{\Psi}}(t_0)=\mathbf{0}$
    \tcr*[r]{Forward sweep}
  \lIf{$\|\tilde{\boldsymbol{\psi}}_i-\boldsymbol{\psi}_i\|<\mathrm{TOL}$ for all $i$}{\Return $\boldsymbol{\Psi},\boldsymbol{\Phi},\boldsymbol{\Lambda}$}
  $\boldsymbol{\Psi}\leftarrow\eta\tilde{\boldsymbol{\Psi}}+(1-\eta)\boldsymbol{\Psi}$
    \tcr*[r]{Relax}
  $\boldsymbol{\Psi}\leftarrow\boldsymbol{\Psi}\,\bigl[\int_{t_0}^{t_1}\boldsymbol{\Psi}^H\mathbf{W}\boldsymbol{\Psi}\,dt\bigr]^{-1/2}$
    \tcr*[r]{Orthonormalize}
  $-\partial_t\boldsymbol{\Phi}=\mathbf{L}^H\boldsymbol{\Phi}+\mathbf{W}\boldsymbol{\Psi},\quad \boldsymbol{\Phi}(t_1)=\mathbf{0}$
    \tcr*[r]{Backward sweep, $\boldsymbol{\Lambda}=\mathbf{I}$}
  $\mathbf{V}\boldsymbol{\Lambda}^{-1}\mathbf{V}^H\leftarrow\int_{t_0}^{t_1}\boldsymbol{\Phi}^H\mathbf{W}^{-1}\boldsymbol{\Phi}\,dt$
    \tcr*[r]{Multiplier (eigendecomposition)}
  $\boldsymbol{\Psi}\leftarrow\boldsymbol{\Psi}\mathbf{V},\quad\boldsymbol{\Phi}\leftarrow\boldsymbol{\Phi}\mathbf{V}\boldsymbol{\Lambda}$
    \tcr*[r]{Rotate modes, scale momentum}
}
\end{algorithm}

\begin{algorithm}[t]
\DontPrintSemicolon
\caption{Anderson update (depth $m$), given the sweep output $\tilde\Psi=\mathcal{G}(\Psi^{k})$}
\label{alg:anderson}
Residual and history:\quad $r^{k}=\tilde\Psi-\Psi^{k}$,\quad $m_k=\min(m,k)$,\quad
  $R_k=\big[\,r^{\,k-m_k},\dots,r^{k}\,\big]$\;
Mixing weights:\quad
  $\displaystyle \boldsymbol{\theta}^{k}=\operatorname*{arg\,min}_{\mathbf 1^{\!\top}\boldsymbol{\theta}=1}
   \big\lVert R_k\,\boldsymbol{\theta}\big\rVert_2$\;
Accelerated update:\quad
  $\displaystyle \Psi^{k+1}=\sum_{j=0}^{m_k}\theta^{k}_j
     \big(\Psi^{\,k-m_k+j}+\eta\,r^{\,k-m_k+j}\big)$\;
\end{algorithm}

%% file: results_instant.tex
\subsection{Results: Instantaneous Canonical Modes}\label{sec:results_instant}
As a first example we compute the instantaneous canonical modes for the Lorenz system \citep{lorenz_deterministic_1963}.
\begin{align}
\dot{x} &= s\,(y - x), \\
\dot{y} &= x\,(\rho - z) - y, \\
\dot{z} &= x y - \beta z.
\end{align}
We compute a base trajectory: $[x_0,y_0,z_0](t)$ which may be a fixed point or a function of time and then linearize the dynamics about that. The linear operator then takes the form 
\begin{equation}
\mathbf{L}(x,y,z) =
\begin{bmatrix}
-s & s & 0 \\
\rho - z_0 & -1 & -x_0 \\
y_0 & x_0 & -\beta
\end{bmatrix}.
\end{equation}
The canonical equations (\ref{eq:dqdt_mat}), (\ref{eq:dpdt_mat}), and (\ref{eq:lambda_mat}) are integrated using an explicit fourth-order Runge–Kutta, fixed step $dt = 2.5e-4$. To avoid numerical drift, the solutions are continuously orthonormalized using the Stiefel projection described in appendix \ref{app:steifel}. An alternative would be to perform a Gram-Schmidt orthonormalization at each time step. 

\begin{figure}
    \centering
    \includegraphics[width=0.995\textwidth]{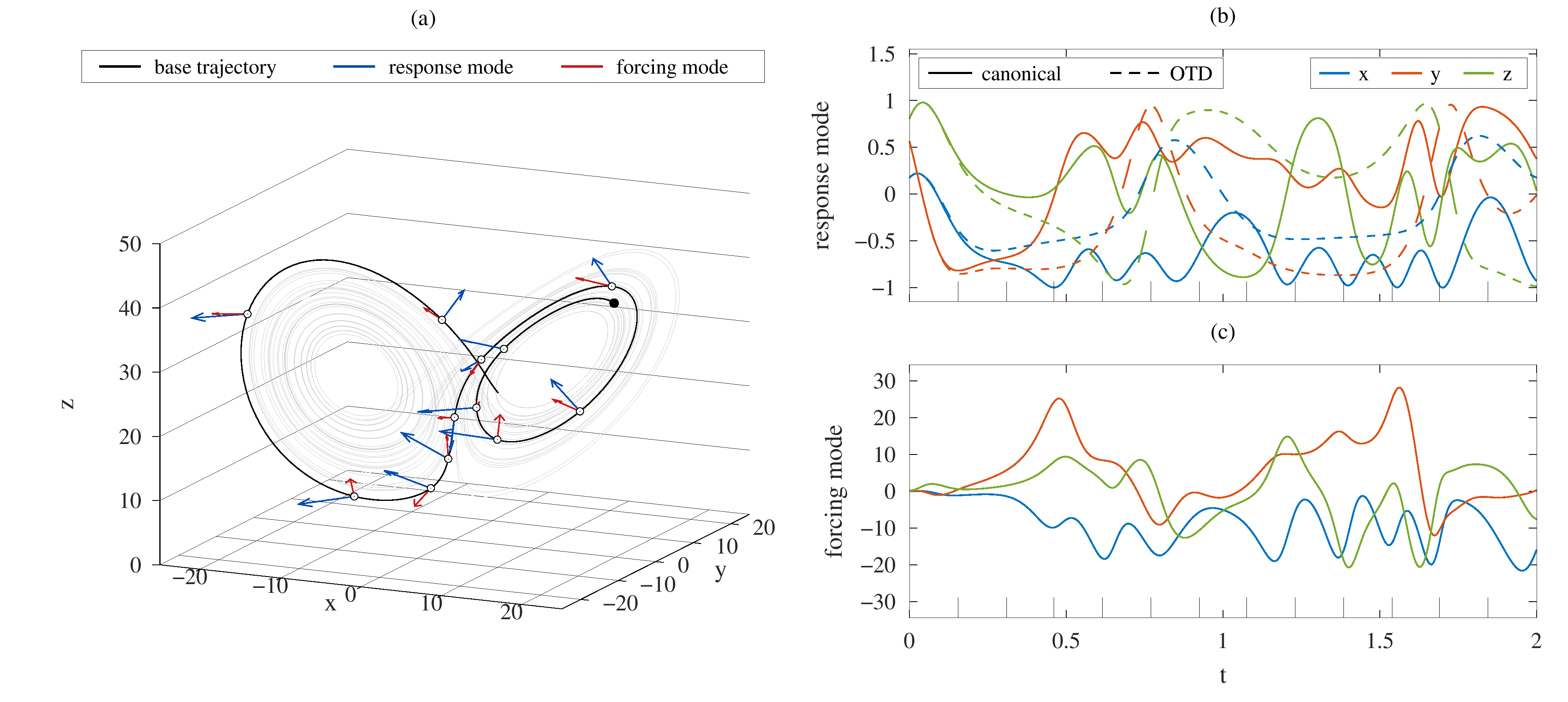}
    \caption{Instantaneous canonical modes of Lorenz63 system for $s = 10$, $\rho = 28$ and $\beta = 8/3$. a) Base trajectory, with canonical modes represented as vectors at various instances in time. b) time history of canonical response modes. c) time history of canonical forcing modes. }
    \label{fig:lorenz_1}
\end{figure}

As a first illustration we consider the parameters $s = 10$, $\rho = 28$ and $\beta = 8/3$ for which we show the trajectory of the leading canonical mode in Figure \ref{fig:lorenz_1}. In Figure \ref{fig:lorenz_1}a we show the base trajectory with the magnitude and direction of canonical forcing and response modes shown at select instances. Figures \ref{fig:lorenz_1}b,c show the time histories of the $x,y,z$ components of the response and forcing modes. We also show the OTD response modes for the same operator as a reference -- OTD has no forcing. We see that the canonical modes generally have higher frequency content and sharper peaks - likely caused by the instability of $-\mathbf{L}^H$ in (\ref{eq:dpdt_mat}). This destabilizing nature is also evidenced in the much larger amplitude of the adjoint momentum $\boldsymbol{\Phi}$.

%% file: results_space_time.tex
\subsection{Space-Time Canonical Modes}\label{sec:results_space_time}
\subsubsection{Validation}
We now illustrate some examples of space-time orthonormal canonical modes. The canonical modes are computed using algorithm \ref{alg:cs_spacetime_psi} with algorithm \ref{alg:anderson}. The details of the numerical integration for all cases in this section are included in appendix \ref{app:solver}. First we demonstrate that when forced at a fixed frequency the canonical modes computed using C-S iteration converge to the resolvent modes at that frequency. The Navier-Stokes operator linearized about a streamwise, spanwise and temporally averaged mean velocity profile $\bar{\mathbf{U}}(y)$ is given by 
\begin{equation}\label{eq:L_nse_1d}
\mathbf{L} = \begin{pmatrix} \mathbf{L} _{\mathrm{OS}} & \mathbf{0}  \\ \mathbf{L} _{\mathrm{C}} & \mathbf{L} _{\mathrm{SQ}} \end{pmatrix},
\end{equation}
with
\begin{align}
\mathbf{L} _{\mathrm{OS}} &= \nabla^{-2}\left[ \frac{1}{Re}\nabla^4 + \mathrm{i}k_x\,\bar{\mathbf{U}}_{yy} - \mathrm{i}k_x \bar{\mathbf{U}} \nabla^2 \right], \\
\mathbf{L} _{\mathrm{C}}  &= -\mathrm{i}k_z\bar{\mathbf{U}}_y, \\
\mathbf{L} _{\mathrm{SQ}} &= \frac{1}{Re}\nabla^2 - \mathrm{i}k_x\bar{\mathbf{U}},
\end{align}
where $y \in [-1,1]$ is the wall normal direction, $[v,\eta]$ are the wall-normal velocity, vorticity fluctuations, and $\nabla^2 \equiv \partial_{yy} - k_x^2-k_z^2$, and $_y$ represent derivatives with respect to $y$. The inner product defining the kinetic energy norm is
\begin{equation}
   \langle \mathbf{q}_i,\mathbf{q}_j\rangle \equiv \left\langle v_i^* v_j + k^{-2}\left(\partial_y v_i^*\,\partial_y v_j + \eta_i^*\eta_j\right)\right\rangle, \qquad k^2 = k_x^2 + k_z^2 
\end{equation}
where $\langle f(y) \rangle \equiv \int_{-1}^{1}f(y)dy$, $\mathbf{q} = [v,\eta]$, and $\|\mathbf{q}\|_{KE} = \sqrt{\langle \mathbf{q},\mathbf{q} \rangle}_{KE}$. As a reference we compute resolvent modes via SVD of the resolvent operator $\mathbf{H}=(i\omega-\mathbf{L})^{-1}$ with $\mathbf{L}$ for a given frequency $\omega$.

\begin{figure}
    \centering
    \includegraphics[width=0.995\textwidth]{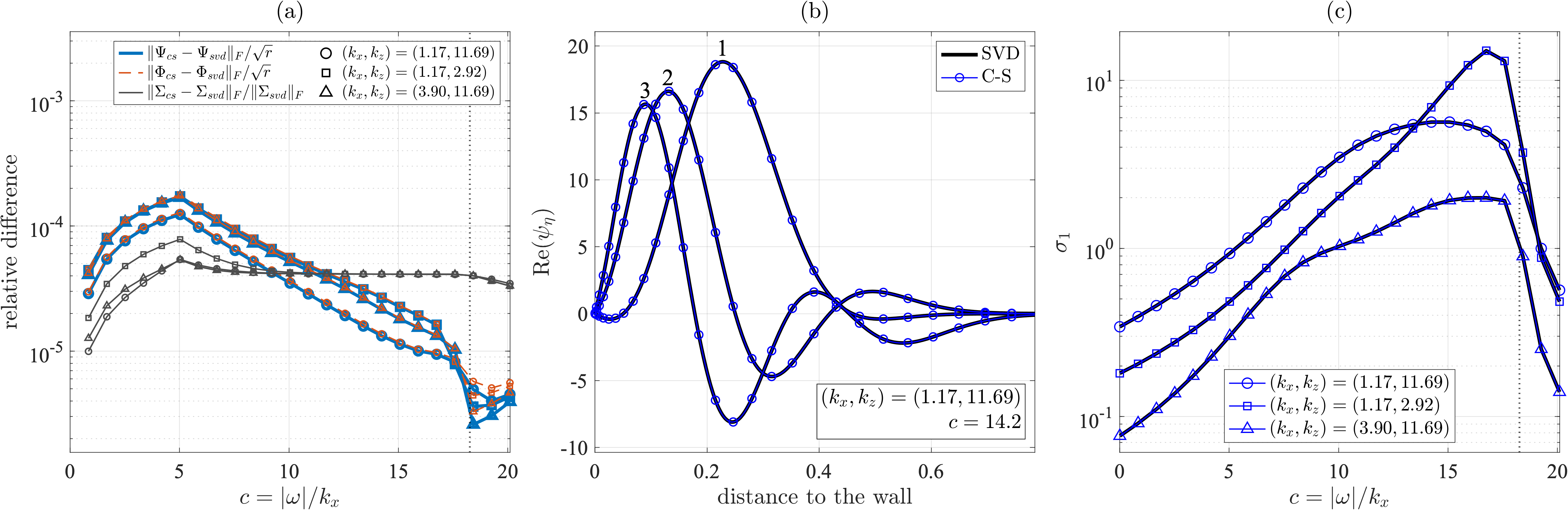}
    \caption{Comparison of SVD based resolvent modes and frequency restricted space-time canonical modes. Normalized Frobenius norms of discrepancies in response modes $\boldsymbol{\Psi}$, forcing modes $\boldsymbol{\Phi}$, and singular values $\boldsymbol{\Sigma}$ all with $r=5$ (a), real parts of $\boldsymbol{\Psi}$ (b)  and leading singular values $\sigma_1$ (c). Only modes with even symmetry about channel centerline are shown.}
    \label{fig:validation_resolvent}
\end{figure}

For the canonical modes the frequency is fixed by retaining only the appropriate frequency component of $\boldsymbol{\Phi}(t)$. This is done by projecting 
\begin{equation}\label{eq:fourier_projection}
    \boldsymbol{\Phi} \rightarrow \left( \frac{1}{T}\int_0^T\boldsymbol{\Phi}(\tau)e^{-i\omega \tau}d\tau\right) e^{i\omega t}
\end{equation}
after each iteration step of algorithm \ref{alg:cs_spacetime_psi}.  Figure \ref{fig:validation_resolvent} compares the space-time canonical modes to SVD based resolvent modes for a turbulent channel flow at $R_\tau = 186$ over a range of $k_x,k_z,\omega$ at fixed $R$. The mean velocity profile is estimated using a Reynolds-Tiederman eddy viscosity model validated in a wide range of previous work. For this symmetric mean flow, resolvent modes come in even and odd (about the centerline) pairs, without loss of generality we show only the even modes. Figure \ref{fig:validation_resolvent}a shows the alignment of the first five response modes, forcing modes and singular values for a range of $k_x, k_z, \omega$.  Figure \ref{fig:validation_resolvent}b compare the response modes for a single parameter set, and figure \ref{fig:validation_resolvent}c shows the leading singular value as a function of frequency for three wave number pairs. The mode shapes and leading singular values are all visually indistinguishable, and the Frobenius norm of the discrepancy is $O(10^{-4})$ or less across the entire tested parameter range.

\begin{figure}
    \centering
    \includegraphics[width=0.995\textwidth]{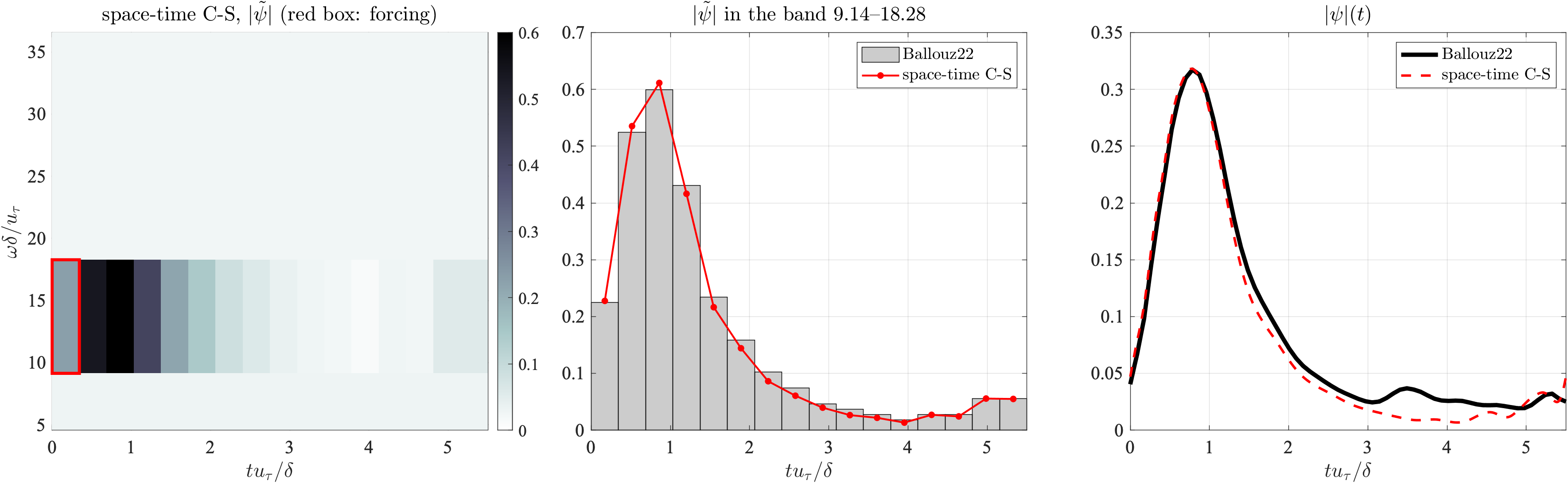}
    \caption{Space-time resolvent validation: comparison with figure 4 in \citet{ballouz_wavelet-based_2022}. (a) Magnitude of the principal response mode for turbulent channel flow under transient forcing, in the frequency-time plane. The forcing window is highlighted in red. (b) Same as in (a) but restricted to the forcing frequency band. Wavelet SVD modes (grey), space-time canonical mode (red dashes).  (c) Magnitude of full response mode as a function of time. Wavelet SVD modes (black), space-time canonical mode (red dashes). $R_{\tau} = 186$, $k_x =1.17$, $k_z = 11.69$, $T=5.5$.}
    \label{fig:ballouz22_amp}
\end{figure}

\begin{figure}
    \centering
    \includegraphics[width=0.995\textwidth]{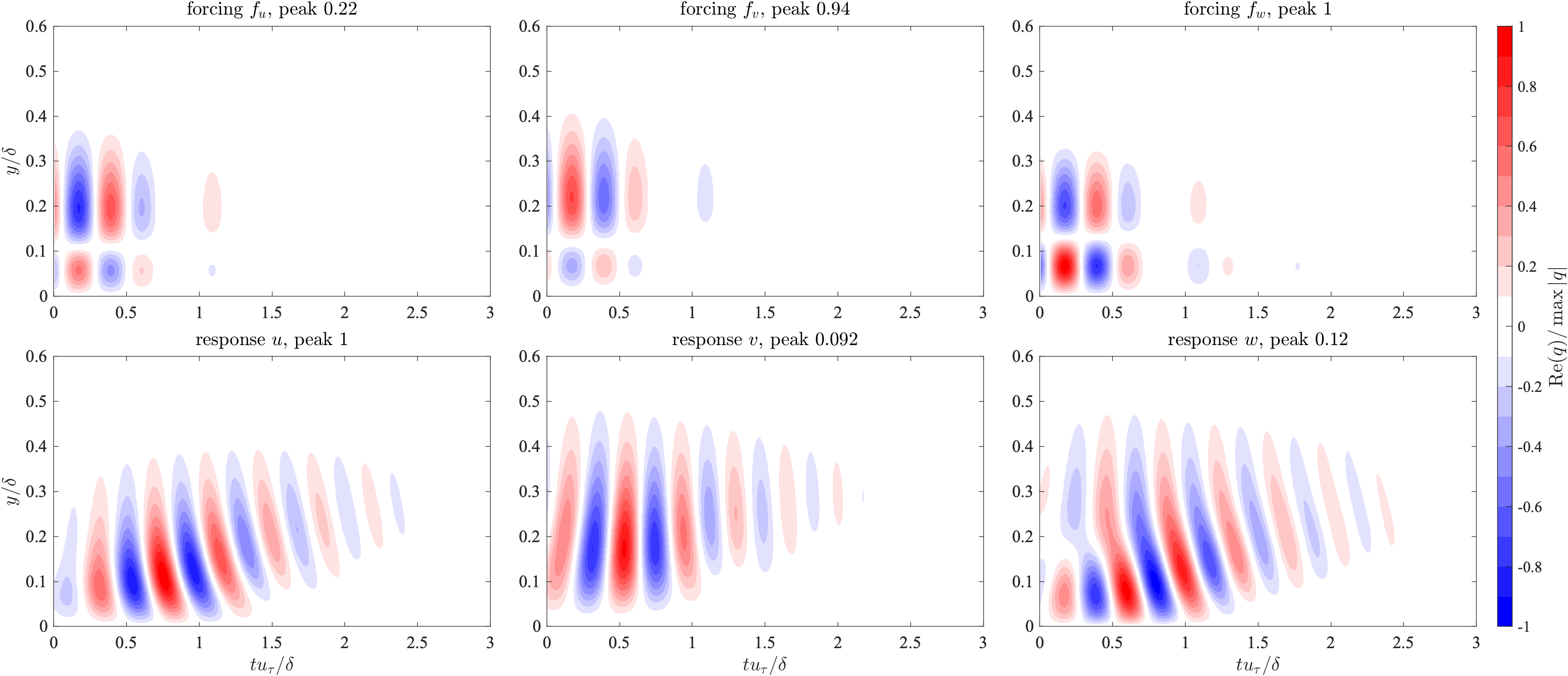}
    \caption{Leading space-time canonical response mode for turbulent channel flow under transient forcing in $t-y$ plane. $R_{\tau} = 186$, $k_x =1.17$, $k_z = 11.69$, $T=5.5$.}
    \label{fig:ballouz22_ty}
\end{figure}

\begin{figure}
    \centering
    \includegraphics[width=0.995\textwidth]{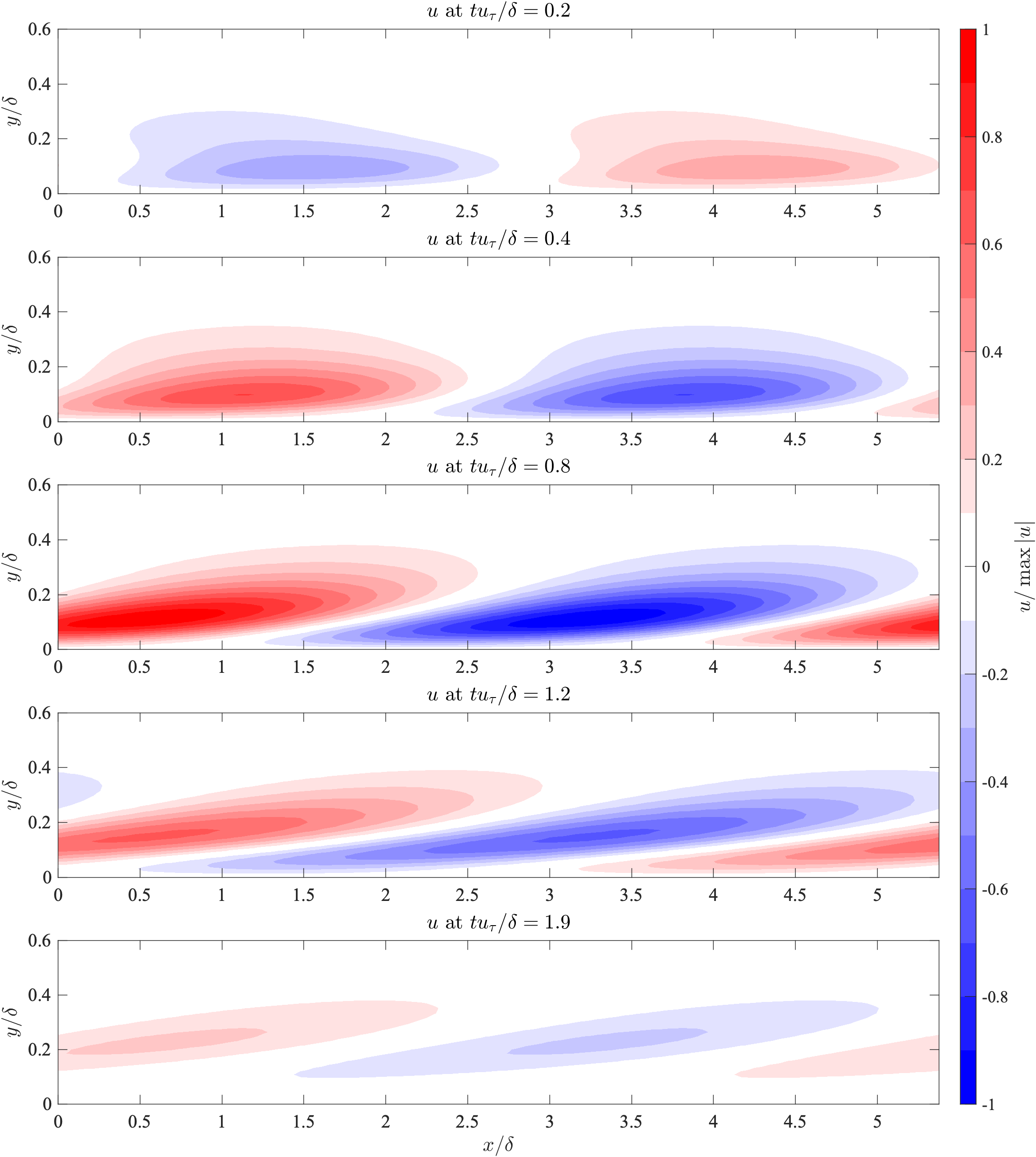}
    \caption{Streamwise velocity component of leading space-time canonical response mode for turbulent channel flow under transient forcing at $z = 0$. Snapshots are shown (from top to bottom) at $t u_{\tau}/\delta = 0.2, 0.4, 0. 8, 1.2, 1.9$.  $R_{\tau} = 186$, $k_x =1.17$, $k_z = 11.69$, $T=5.5$.}
    \label{fig:ballouz22_xy}
\end{figure}

Next we consider a forcing localized in frequency and time. To this end we follow the case of \citet{ballouz_wavelet-based_2022} who consider forcing restricted to a single wavelet. In our C-S iteration this is implemented by projecting the solution at each grid point onto a single wavelet as follows
\begin{equation}\label{eq:wavelet_projection}
\boldsymbol{\Phi} \rightarrow \left( \frac{\int_0^T\boldsymbol{\Phi}(\tau)\,w(\tau)\,d\tau}{\int_0^T w^2(\tau)\,d\tau}\right) w(t),
\end{equation}\
where $w(t)$ is the Shannon wavelet used in \citet{ballouz_wavelet-based_2024}. We refer to our solution as the \textit{wavelet-projected} space-time canonical mode and the reference as the wavelet-based resolvent mode. The parameters are fixed at $R_{\tau} = 186$, $k_x =1.17$, $k_z = 11.69$ corresponding to $(\lambda_x^+ = 1000, \lambda_z^+ = 100)$, and the time window is set to $T=5.5$, and the Shannon wavelet band is $9.14 \leq |\omega| \leq 18.28$. The results are summarized in figures \ref{fig:ballouz22_amp} -  \ref{fig:ballouz22_xy}. Figure \ref{fig:ballouz22_amp}a shows the spread of the leading wavelet projected space-time canonical mode in the $t-\omega$ plane, the red box indicates the support of the forcing. We see that the mode stays largely within the forcing frequency band and decays with time.  Figure \ref{fig:ballouz22_amp}b shows the amplitude of the leading response mode within that forcing frequency band. Our results are shown in red, and the results from \citep{ballouz_wavelet-based_2022} are shown in grey. Figure \ref{fig:ballouz22_amp}c shows the amplitude of the full (across all frequencies) leading response mode as a function of time. The agreement within the forcing band shown in (b) is excellent, and while there is some discrepancy in the full mode amplitude between $t=3$ and $t = 5$ in (c) there is strong agreement over the vast majority of the amplitude trajectory. The spatial-temporal structure of the leading mode is shown in figures \ref{fig:ballouz22_ty} -  \ref{fig:ballouz22_xy}. Figure  \ref{fig:ballouz22_ty} shows the 3 components of both the leading forcing and response mode in the $t-y$ plane. As expected the forcing is compactly supported in time near the start of the window. The response mode exhibits a strong dominant frequency and has spatial support which drifts up from the wall as it decays in time. 
Finally, in figure \ref{fig:ballouz22_xy} we show five snapshots of the mode in the $x-y$ plane, which should be compared to figure 5 in \citet{ballouz_wavelet-based_2022}. The qualitative agreement with that work is very good -- our results display the same growth and decay cycle as well as the same streamwise tilting of the mode shapes.


\subsubsection{2D Time Varying Flow}
\begin{figure}
    \centering
    \includegraphics[width=0.995\textwidth]{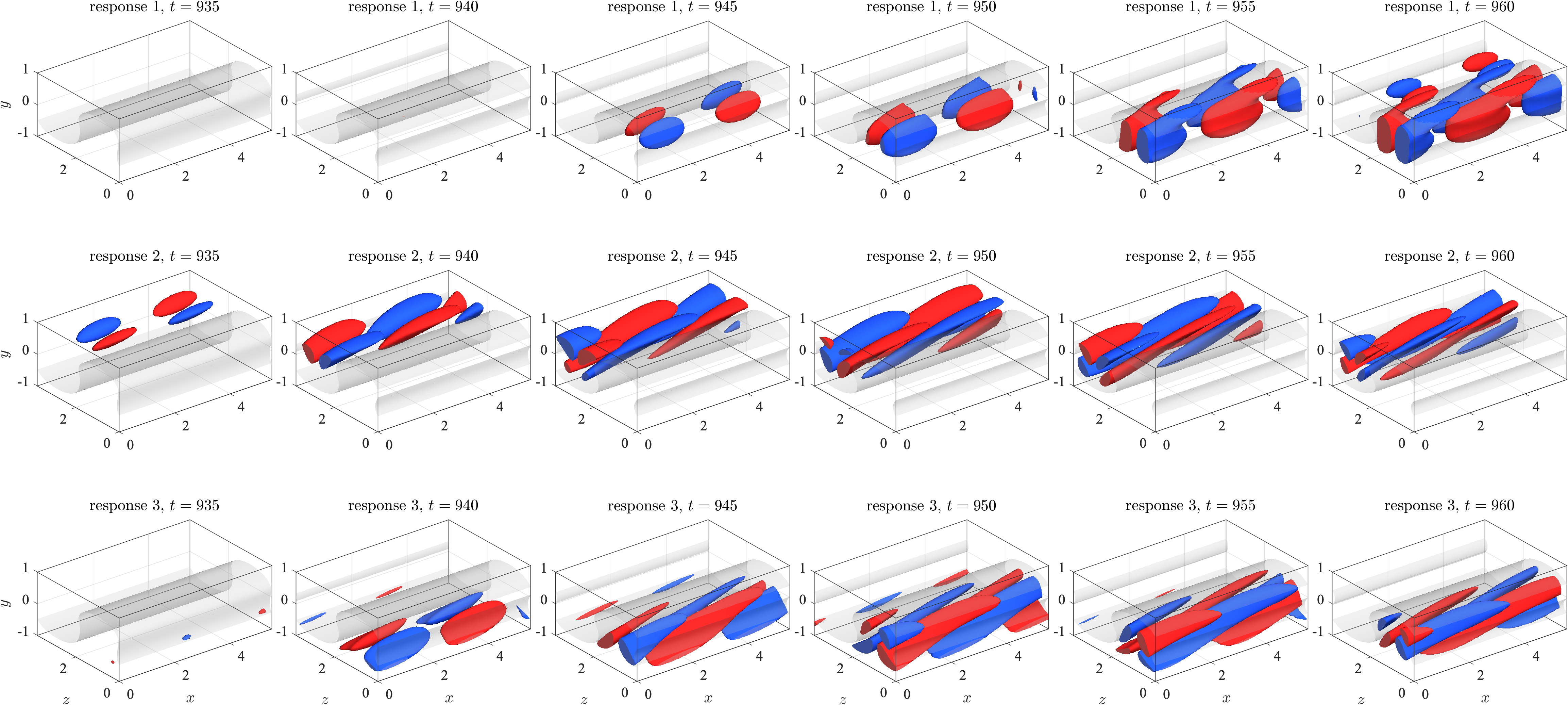}
    \caption{Isocontour snapshots of streamwise velocity component of 2D response mode $\boldsymbol{\Psi}_j$ for $j=1,2,3$ for Couette flow at $R_{\tau}=34$ and $k_x=1.14$.}
    \label{fig:2d3c_psi}
\end{figure}

\begin{figure}
    \centering
    \includegraphics[width=0.995\textwidth]{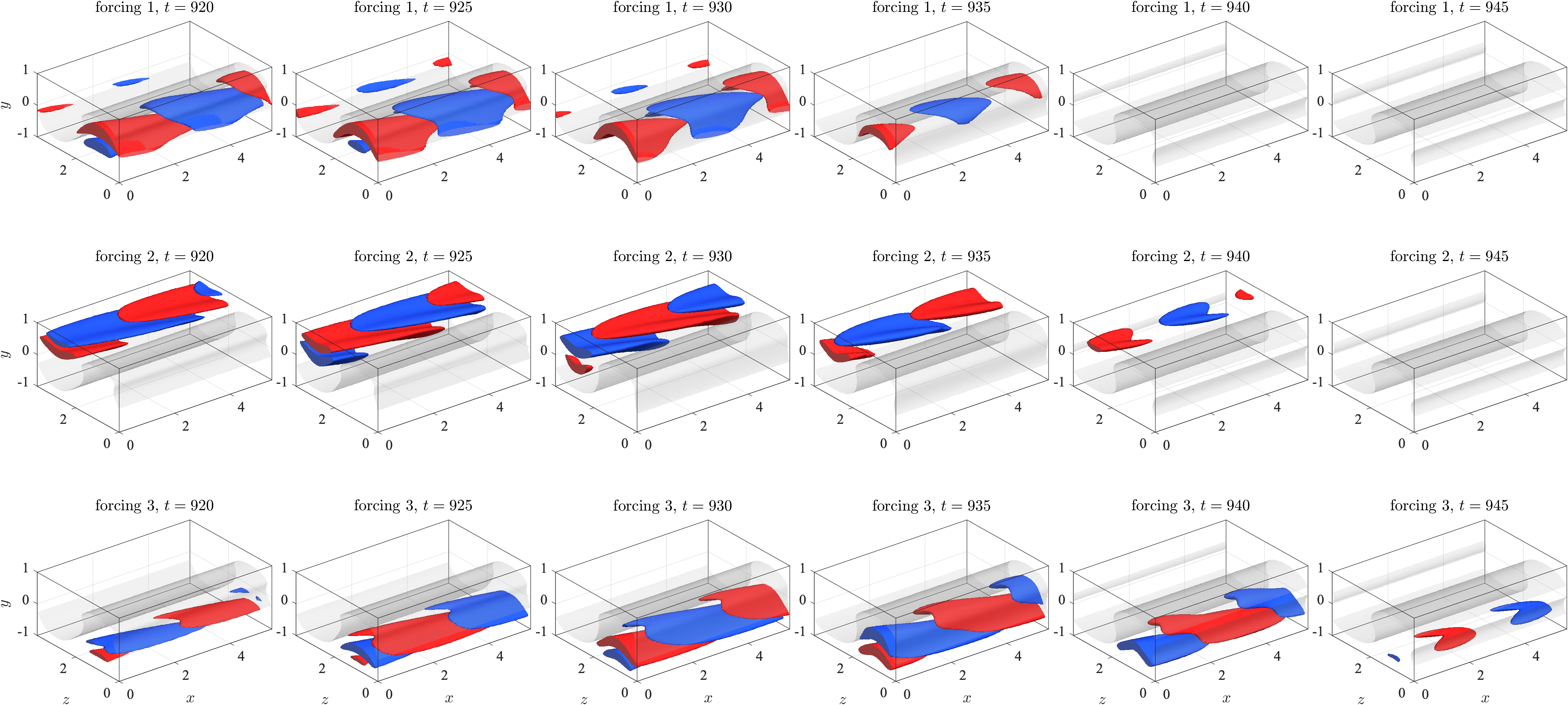}
    \caption{Isocontour snapshots of spanwise component of 2D forcing mode $\boldsymbol{\Phi}_j$ for $j=1,2,3$ for Couette flow at $R_{\tau}=34$ and $k_x=1.14$.}
    \label{fig:2d3c_phi}
\end{figure}

\begin{figure}
    \centering
    \includegraphics[width=0.995\textwidth]{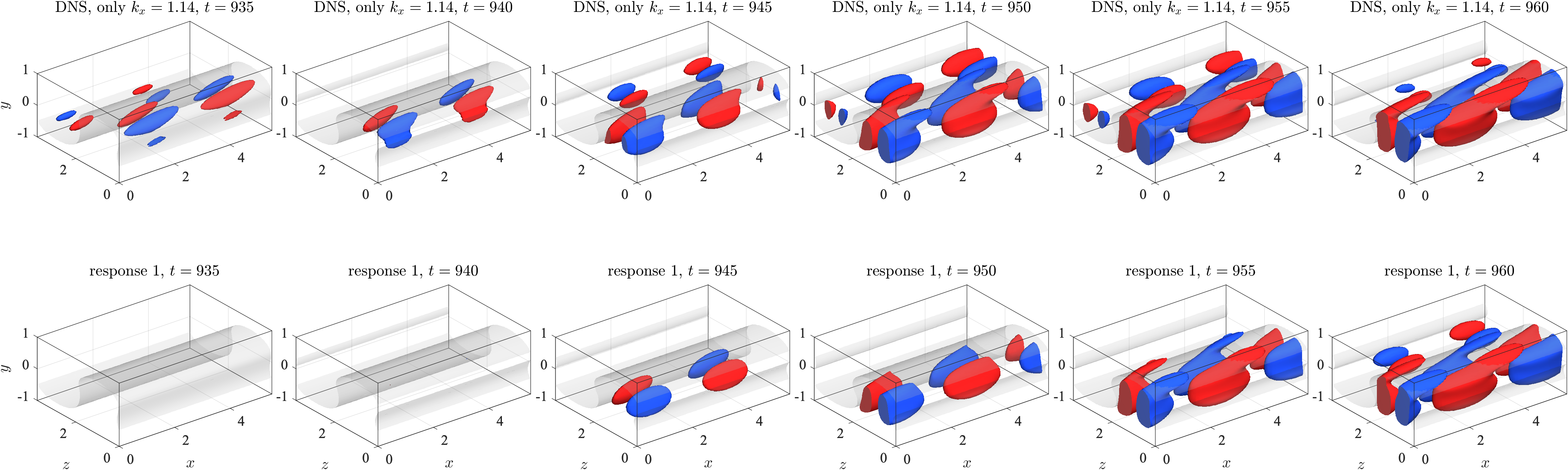}
    \caption{Normalized isocontour snapshots of streamwise velocity component of leading 2D response mode $\boldsymbol{\Psi}_1$ for Couette flow at $R_{\tau}=34$ and $k_x=1.14$ compared to the Fourier mode taken from DNS. }
    \label{fig:2d3c_psi_vs_dns}
\end{figure}

Having demonstrated the mathematical equivalence between space-time canonical modes and resolvent modes we now demonstrate the canonical framework on a 2-dimensional 3-component (2D3C) flow. In this case the linearized NS operator is given by
\begin{equation}\label{eq:L_nse_2d3c}
\mathbf{L}(t) = \begin{pmatrix} \mathbf{L}_{\mathrm{OS}} & \mathbf{L}_{\mathrm{C}_1} \\ \mathbf{L}_{\mathrm{C}_2} & \mathbf{L}_{\mathrm{SQ}} \end{pmatrix},
\end{equation}
with
\begin{align}
\mathbf{L}_{\mathrm{OS}} &= \nabla^{-2}\left[ \frac{1}{Re}\nabla^4 - \nabla_h^2\,\mathbf{N}^{v}_{v} + \partial_y\left( \mathrm{i}k_x\,\mathbf{N}^{u}_{v} + \partial_z\,\mathbf{N}^{w}_{v} \right) \right], \\
\mathbf{L}_{\mathrm{C}_1} &= \nabla^{-2}\left[ -\nabla_h^2\,\mathbf{N}^{v}_{\eta} + \partial_y\left( \mathrm{i}k_x\,\mathbf{N}^{u}_{\eta} + \partial_z\,\mathbf{N}^{w}_{\eta} \right) \right], \\
\mathbf{L}_{\mathrm{C}_2} &= -\partial_z\,\mathbf{N}^{u}_{v} + \mathrm{i}k_x\,\mathbf{N}^{w}_{v}, \\
\mathbf{L}_{\mathrm{SQ}} &= \frac{1}{Re}\nabla^2 - \partial_z\,\mathbf{N}^{u}_{\eta} + \mathrm{i}k_x\,\mathbf{N}^{w}_{\eta},
\end{align}
where $\nabla_h^2 = \partial_{zz} - k_x^2$, $\nabla^2 = \partial_{yy} + \nabla_h^2$, and $\mathbf{N}^{i}_{v}$, $\mathbf{N}^{i}_{\eta}$ are the contributions of $v$ and $\eta$ to component $i$ of $(\bar{\mathbf{U}}\cdot\nabla)\mathbf{u} + (\mathbf{u}\cdot\nabla)\bar{\mathbf{U}}$,
\begin{equation}\label{eq:N_nse_2d3c}
\begin{pmatrix} \mathbf{N}^{u}_{v} & \mathbf{N}^{u}_{\eta} \\ \mathbf{N}^{v}_{v} & \mathbf{N}^{v}_{\eta} \\ \mathbf{N}^{w}_{v} & \mathbf{N}^{w}_{\eta} \end{pmatrix}
=
\begin{pmatrix}
\mathbf{D} & \bar{\mathbf{U}}_y & \bar{\mathbf{U}}_z \\
\mathbf{0} & \mathbf{D} + \bar{\mathbf{V}}_y & \bar{\mathbf{V}}_z \\
\mathbf{0} & \bar{\mathbf{W}}_y & \mathbf{D} + \bar{\mathbf{W}}_z
\end{pmatrix}
\begin{pmatrix}
-\mathrm{i}k_x\nabla_h^{-2}\partial_y & \nabla_h^{-2}\partial_z \\
\mathbf{I} & \mathbf{0} \\
-\nabla_h^{-2}\partial_y\partial_z & -\mathrm{i}k_x\nabla_h^{-2}
\end{pmatrix},
\end{equation}
and $\mathbf{D} = \mathrm{i}k_x\bar{\mathbf{U}} + \bar{\mathbf{V}}\,\partial_y + \bar{\mathbf{W}}\,\partial_z$ is advection by the mean flow $[\bar{\mathbf{U}},\bar{\mathbf{V}},\bar{\mathbf{W}}](y,z,t)$. 
\\
\\
\emph{\textbf{Plane Couette Flow}}\\
As a first example we consider a relatively simple configuration: incompressible plane Couette flow at Reynolds number $R = 400$ ($R_{\tau} \approx 34$). The domain is $[x,y,z] \in [7\pi/4 \times 2 \times 6\pi/5]$ following \citet{hamilton_regeneration_1995}. The domain is spectral in $x$ and $z$  and the wall normal coordinate $y$ is defined on a Chebyshev grid. We use $N_{k_x}=19$, $N_{k_z} = 31$, and $N_y = 35$. The time integration is performed using a second-order exponential Runge-Kutta scheme with a time step of $\Delta t = 0.04$.  The code was validated against the open source code ChannelFlow and can be found at the link in the data availability section. The numerical details of the time integration used to compute the canonical modes are summarized in appendix \ref{app:solver}.
We focus here on the fundamental streamwise wavenumber $k_x = 1.14$ and a single time window $t \in [920,960]$ displaying particularly low-rank dynamics. Figures \ref{fig:2d3c_psi} and \ref{fig:2d3c_phi} show isocontour snapshots of the first three response and forcing modes respectively. Figure 
\ref{fig:2d3c_psi_vs_dns} compares the trajectory of the leading response mode $\boldsymbol{\Psi}_1$ to the corresponding Fourier mode computed directly from the DNS. The amplitudes are normalized to facilitate comparison.  The agreement is remarkable. Since the mode starts from rest, there is some meaningful discrepancy in the first half of the window, but by the halfway point the single response mode resembles the true Fourier mode remarkably well. Although we acknowledge that this flow is relatively simple and such good agreement is unlikely at higher Reynolds numbers.


\noindent{
\emph{\textbf{Temporally Evolving Jet}}}\\
As a next example we consider the same 2D decaying jet analyzed in \citet{AmiriMargavi2024}. This flow is natively 2D and not 2D3C as the Couette example. In this case the state is a single scalar streamfunction, where the velocity is recovered by $[u,v] = [\partial_y\psi, -\partial_x\psi]$, and the linear operator for $\psi$ is
\begin{equation}
\mathbf{L}(t) = \nabla^{-2}\left[\frac{1}{R}\nabla^4 - \left(\bar{U}\partial_x + \bar{V}\partial_y\right)\nabla^2
+ (\partial_x\bar{\Omega})\,\partial_y - (\partial_y\bar{\Omega})\,\partial_x\right],
\label{eq:jet_operator}
\end{equation}
where $[\bar{U},\bar{V}](x,y,t)$ is the base flow and $\bar{\Omega} = \partial_x\bar{V} - \partial_y\bar{U}$ is its vorticity. 
The domain is a periodic box of length $H$ with an initial laminar velocity field
\begin{equation}
  \boldsymbol{u}(x,y,0) = \left( U_0(y),0 \right),
\end{equation}
with 
\begin{equation}
  \frac{U_0(y)}{u_m} = \frac{1}{2}\left[ \tanh\!\left(\frac{y-y_s}{\delta}\right)
  - \tanh\!\left(\frac{y-y_e}{\delta}\right) - 1 \right],
\end{equation}
with $y_s = 0.45H$, $y_e = 0.55H$, and $\delta = 0.01H$. The velocity scale  $u_m$ represents the difference between the centerline velocity of the jet and the  surrounding fluid. At $t = 0$ this laminar profile is seeded with divergence free perturbation of the form
\begin{equation}
    A_1 \cos\!\left(4\pi x/H\right)   + A_2 \cos\!\left(2\pi x/H\right) 
\end{equation}
with $A_1 \sim O(10^{-4})$ and $A_2 \sim O(10^{-9})$. This form was chosen to reproduce -- as closely as possible --  the flow described in \citet{AmiriMargavi2024}. The Reynolds number is defined as $R = u_m H/\nu = 10^4$ and time is nondimensionalized by $H/u_m$.  The incompressible NSE are solved in velocity-vorticity form on a $128\times 128$ spectral grid integrated using 4th-order Runge-Kutta with $\Delta t = 0.003125$ with the $2/3$ rule applied to avoid aliasing. 

\begin{figure}
    \centering
    \includegraphics[width=0.995\textwidth]{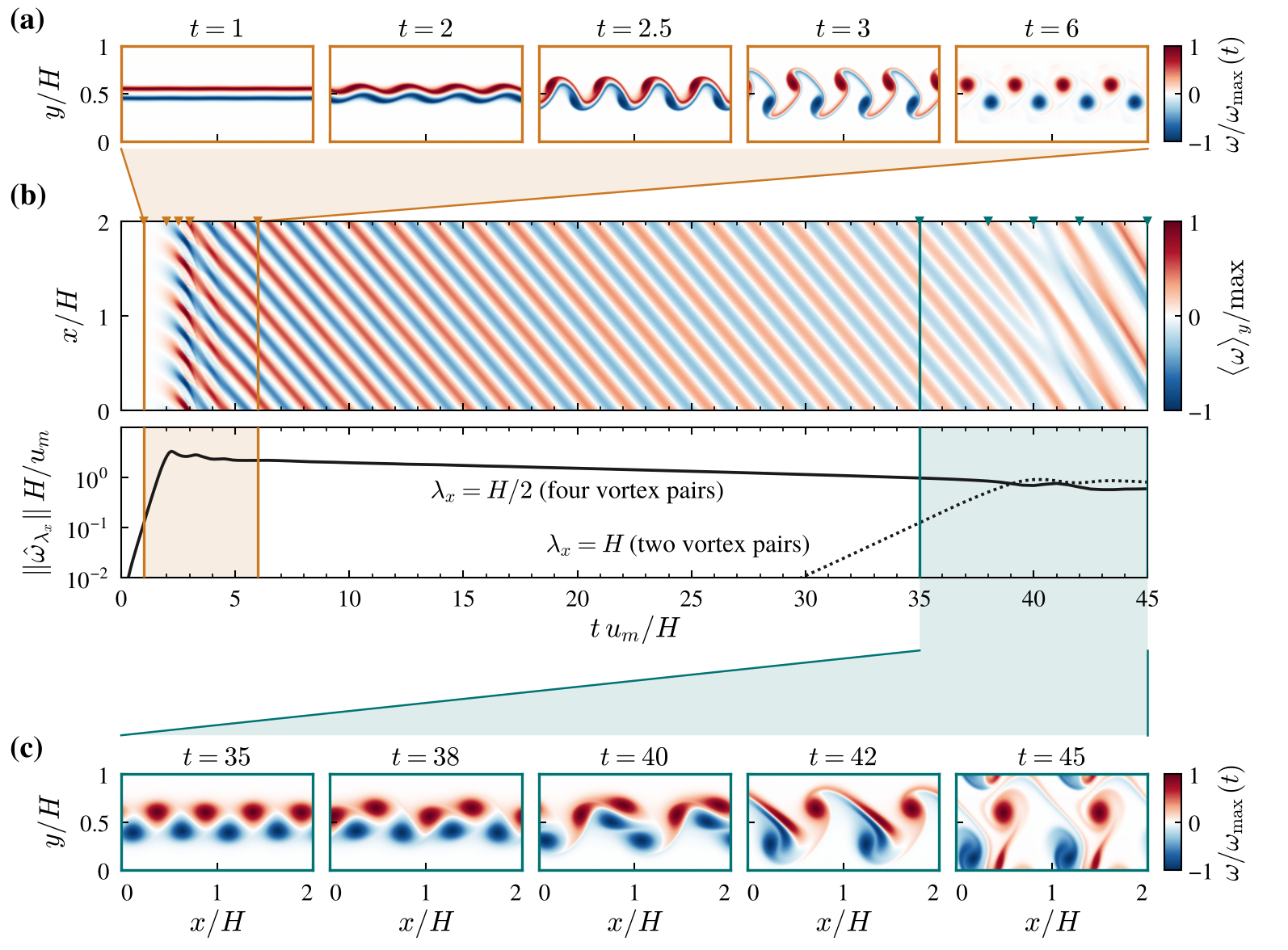}
    \caption{Temporally evolving 2D jet. (a) initial instability formation and vortex roll up. (b) Space-time diagram of vertically integrated vorticity, and time evolution of $\lambda_x = H/2, H$ Fourier modes. (c) vortex merging starting at $t = 35.$ Each snapshots in (a) and (c) are normalized by its own maximum value. }
    \label{fig:jet_base_flow}
\end{figure}

The time evolution of the jet is illustrated in figure \ref{fig:jet_base_flow}. Figure \ref{fig:jet_base_flow} shows the space-time diagram of the vertically integrated vorticity and the time evolution of the Fourier modes with $\lambda_x = H/2$ and $\lambda_x = H$. The flow undergoes two distinct transitionary phases. First, between $t=0$ and $t=5$, the initial instability manifests in roll-up of the shear layer with characteristic wavelength $\lambda_x = H/2$. This is seen in the snapshots shown in (a) which show the (normalized at each snapshot) vorticity. These vortices then slowly decay until at $T\approx 35$ they merge and form vortices with characteristic wavelength $\lambda_x = H$ -- shown in (c). We compute the space-time canonical modes about the 2D jet for these two time windows: \textit{vortex roll-up} $t\in [1,6]$ and \textit{vortex pairing} $t \in [35,45]$. In this case the canonical modes are computed about a full trajectory -- as is the norm in OTD theory -- rather than about a mean of a higher dimensional flow -- as is done in the resolvent context. 

\begin{figure}
    \centering
    \includegraphics[width=0.995\textwidth]{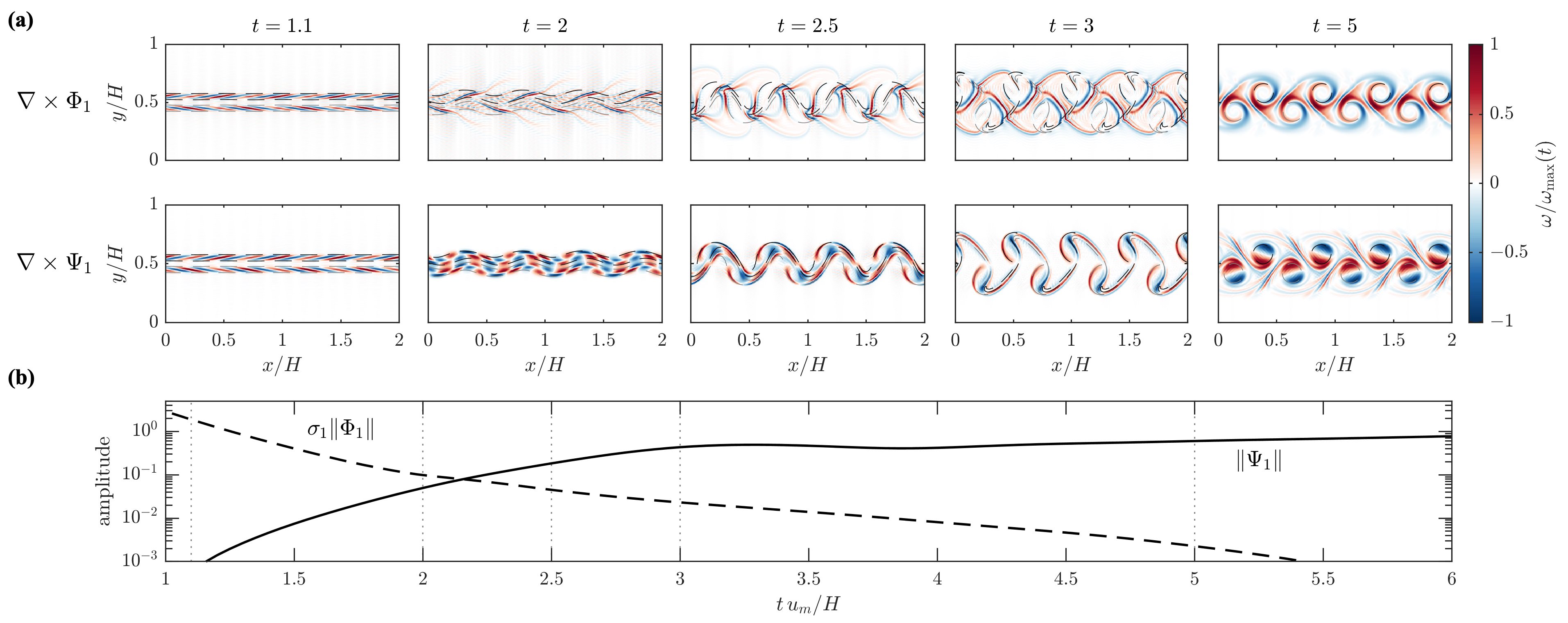}
    \caption{Leading space-time canonical response and forcing modes about temporally evolving jet in vortex roll-up phase $t \in [1,6]$. (a) Snapshots of vorticity normalized by its own maximum value. Dashed lines are contours of the base flow. (b) Mode norms over the time window. }
    \label{fig:jet_modes_roll}
\end{figure}

\begin{figure}
    \centering
    \includegraphics[width=0.995\textwidth]{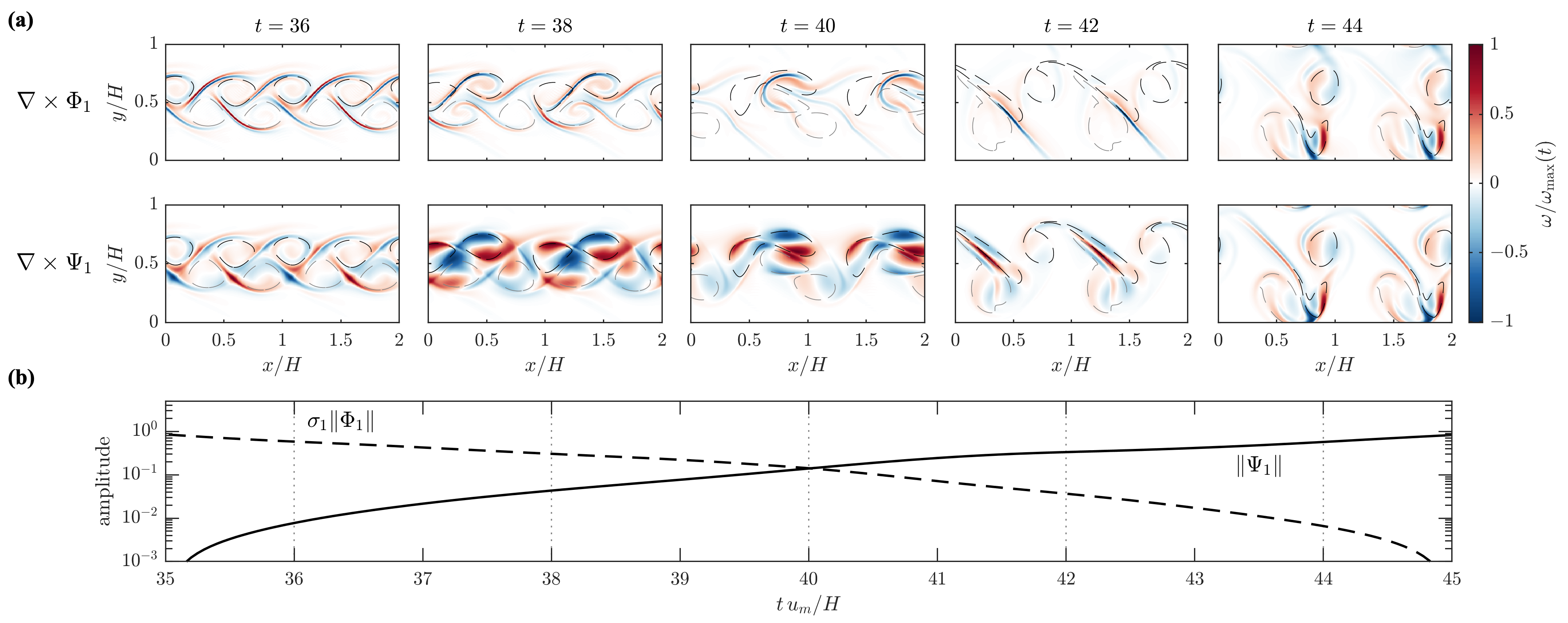}
    \caption{Leading space-time canonical response and forcing modes about temporally evolving jet in vortex pairing phase $t \in [35,45]$. (a) Snapshots of vorticity normalized by its own maximum value. Dashed lines are contours of the base flow. (b) Mode norms over the time window. }
    \label{fig:jet_modes_pair}
\end{figure}

The leading canonical response and forcing modes are shown for the  periods: $t\in [1,6]$ (vortex roll-up) and  $t \in [35,45]$ (vortex pairing) in figures \ref{fig:jet_modes_roll} and \ref{fig:jet_modes_pair} respectively. For improved readability, each snapshot is normalized by its own maximum value, the norms are shown in sub figure (b). For illustrative purposes we show twice the computational domain in the $x$ direction and contours of the base flow (dashed lines). 

In the vortex roll-up phase, the optimal forcing and response trajectories begin as tilted streaks in the shear layer with similar characteristic length scale. The optimal forcing transitions to a smaller characteristic length scale, which merge and are then stretched \textit{between} the vortex pairs of the base flow. The tilted streaks of optimal response on the other hand merge into larger scale structure and then are stretched \textit{within} the vortices of the base flow. 

In the vortex pairing phase the optimal forcing trajectory begins as thin strands between the vortices of the base flow which fold in on themselves as the vortices merge and are then again stretched along the new vorticity gradients. The trajectory of optimal response begins with similarly stretched structures which -- unlike the forcing -- diffuse and lead to the formation of a vortex pair superimposed on the base flow vortex. These vortex pairs then are again stretched by the base flow in a manner similar to the optimal forcing.



\subsection{3D Time-Varying Flow}\label{sec:results_3d}
To demonstrate the computational efficiency of the canonical mode framework we consider a fully 3D time varying base flow $[\bar{\mathbf{U}},\bar{\mathbf{V}},\bar{\mathbf{W}}](x,y,z,t)$. 
We consider a temporal filter where the flow is split into a slow and fast component
\begin{equation}
    \mathbf{U}(x,y,z,t) =  \bar{\mathbf{U}}_{slow} +  \mathbf{U}_{fast} = \sum^m_{n=0}\mathbf{U}_ne^{i\omega_0nt} + \sum^M_{n=m+1}\mathbf{U}_ne^{i\omega_0nt}
\end{equation}
where $m$ is a user defined cutoff. We then linearize the flow about $\bar{\mathbf{U}}_{slow}$ with the canonical modes then representing the potential fluctuations about that base flow. Note that as $m \rightarrow 0$, the base flow is simply the time average, and as $m \rightarrow M$ the base flow is the full trajectory.  To preserve notational simplicity we simply refer to the base flow $\bar{\mathbf{U}}_{slow}$ as the \textit{mean} $\bar{\mathbf{U}}$. We note that resolvent analysis performed about a 3D steady mean flow is refered to in the literature as triglobal resolvent analysis \citep{Ribeiro2023,Farghadan2025}.

Linearizing about a 3-component 3-dimensional flow results in a linear operator of the form
\begin{equation}\label{eq:L_nse_3d}
\mathbf{L}(t) = \begin{pmatrix} \mathbf{L}_{\mathrm{OS}} & \mathbf{L}_{\mathrm{C}_1} \\ \mathbf{L}_{\mathrm{C}_2} & \mathbf{L}_{\mathrm{SQ}} \end{pmatrix},
\end{equation}
with
\begin{align}
\mathbf{L}_{\mathrm{OS}} &= \nabla^{-2}\left[ \frac{1}{Re}\nabla^4 - \nabla_h^2\,\mathbf{N}^{v}_{v} + \partial_y\left( \partial_x\,\mathbf{N}^{u}_{v} + \partial_z\,\mathbf{N}^{w}_{v} \right) \right], \\
\mathbf{L}_{\mathrm{C}_1} &= \nabla^{-2}\left[ -\nabla_h^2\,\mathbf{N}^{v}_{\eta} + \partial_y\left( \partial_x\,\mathbf{N}^{u}_{\eta} + \partial_z\,\mathbf{N}^{w}_{\eta} \right) \right], \\
\mathbf{L}_{\mathrm{C}_2} &= -\partial_z\,\mathbf{N}^{u}_{v} + \partial_x\,\mathbf{N}^{w}_{v}, \\
\mathbf{L}_{\mathrm{SQ}} &= \frac{1}{Re}\nabla^2 - \partial_z\,\mathbf{N}^{u}_{\eta} + \partial_x\,\mathbf{N}^{w}_{\eta},
\end{align}
where $\nabla_h^2 = \partial_{xx} + \partial_{zz}$, $\nabla^2 = \partial_{yy} + \nabla_h^2$, and $\mathbf{N}^{i}_{v}$, $\mathbf{N}^{i}_{\eta}$ are the contributions of $v$ and $\eta$ to component $i$ of the convective term $(\bar{\mathbf{U}}\cdot\nabla)\mathbf{u} + (\mathbf{u}\cdot\nabla)\bar{\mathbf{U}}$,
\begin{equation}\label{eq:N_nse_3d}
\begin{pmatrix} \mathbf{N}^{u}_{v} & \mathbf{N}^{u}_{\eta} \\ \mathbf{N}^{v}_{v} & \mathbf{N}^{v}_{\eta} \\ \mathbf{N}^{w}_{v} & \mathbf{N}^{w}_{\eta} \end{pmatrix}
=
\begin{pmatrix}
\mathbf{D} + \bar{\mathbf{U}}_x & \bar{\mathbf{U}}_y & \bar{\mathbf{U}}_z \\
\bar{\mathbf{V}}_x & \mathbf{D} + \bar{\mathbf{V}}_y & \bar{\mathbf{V}}_z \\
\bar{\mathbf{W}}_x & \bar{\mathbf{W}}_y & \mathbf{D} + \bar{\mathbf{W}}_z
\end{pmatrix}
\begin{pmatrix}
-\nabla_h^{-2}\partial_x\partial_y & \nabla_h^{-2}\partial_z \\
\mathbf{I} & \mathbf{0} \\
-\nabla_h^{-2}\partial_y\partial_z & -\nabla_h^{-2}\partial_x
\end{pmatrix},
\end{equation}
and $\mathbf{D} = \bar{\mathbf{U}}\,\partial_x + \bar{\mathbf{V}}\,\partial_y + \bar{\mathbf{W}}\,\partial_z$ is advection by the mean flow $[\bar{\mathbf{U}},\bar{\mathbf{V}},\bar{\mathbf{W}}](x,y,z,t)$. The plane average of the perturbation, $k_x=k_z=0$, has $v=\eta=0$ and $\nabla_h^{-2}$ does not exist. Its unknowns are $[u_0,w_0](y,t)$, which add $[u_0,0,w_0]$ to the velocity in \eqref{eq:N_nse_3d} and obey
\begin{equation}\label{eq:L_nse_3d_mean}
\partial_t u_0 = \frac{1}{Re}\partial_{yy}u_0 - \left\langle \mathbf{N}^{u} \right\rangle_{xz}, \qquad
\partial_t w_0 = \frac{1}{Re}\partial_{yy}w_0 - \left\langle \mathbf{N}^{w} \right\rangle_{xz},
\end{equation}
where $\mathbf{N}^{u}$ and $\mathbf{N}^{w}$ are the full convective terms and $\langle\cdot\rangle_{xz}$ is the average over $x$ and $z$.

\begin{figure}
    \centering
    \includegraphics[width=0.995\textwidth]{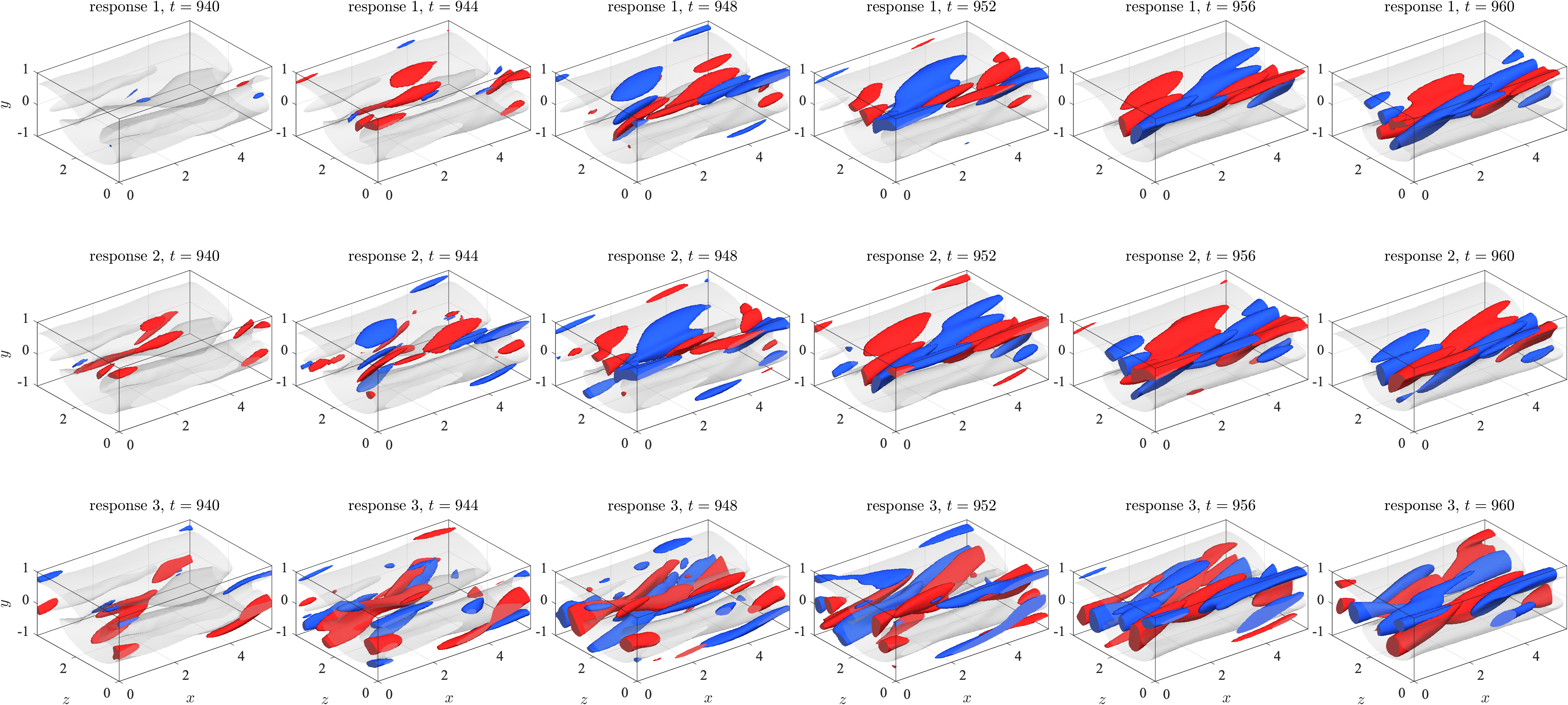}
    \caption{Isocontour snapshots of streamwise velocity component of 3D response mode $\boldsymbol{\Psi}_j$ for $j=1,2,3$ for Couette flow at $R_ = 400$ and $\omega_c = 0.2$.}
    \label{fig:3d3c_psi}
\end{figure}

\begin{figure}
    \centering
    \includegraphics[width=0.995\textwidth]{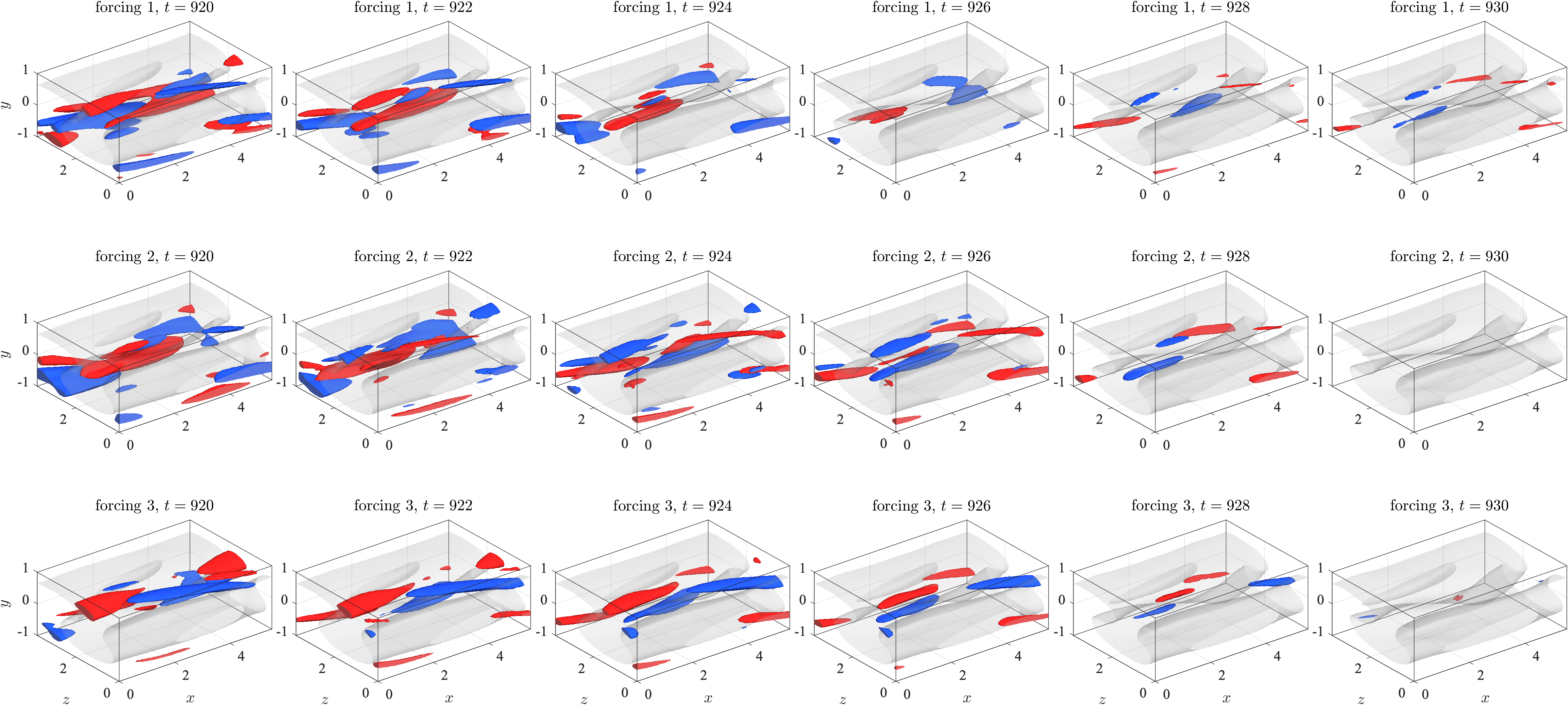}
    \caption{Isocontour snapshots of spanwise component of 3D forcing mode $\boldsymbol{\Phi}_j$ for $j=1,2,3$ for Couette flow at $R= 400$ and $\omega_c=0.2$.}
    \label{fig:3d3c_phi}
\end{figure}

\begin{figure}
    \centering
    \includegraphics[width=0.995\textwidth]{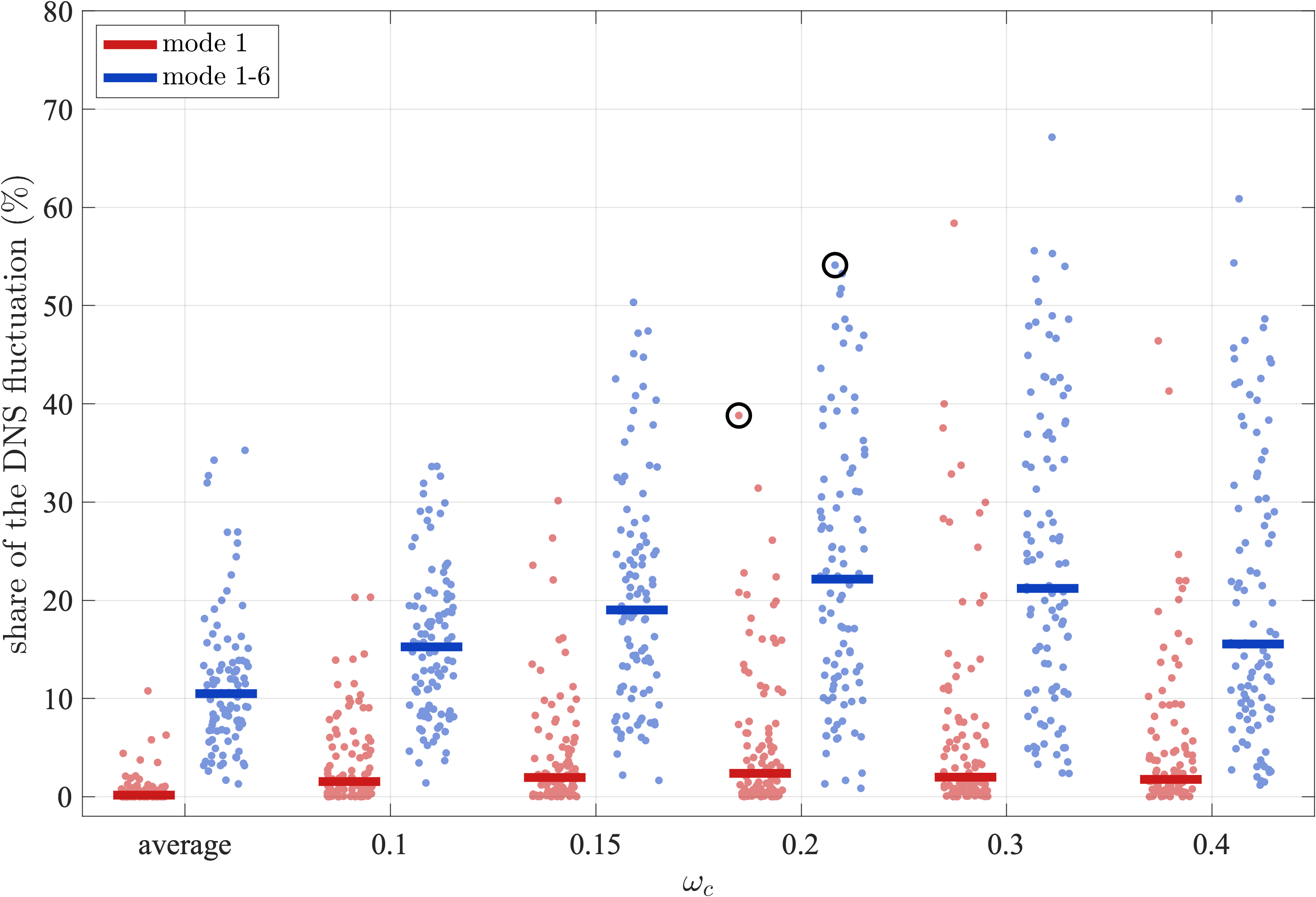}
    \caption{Shares of the DNS fluctuation energy contained in the leading (red) and first six (blue) 3D space-time canonical modes. $R = 400$, for range of $\omega_c$. Each point corresponds to a different time window $t \in [t_0,t_0+T]$.}
    \label{fig:3d3c_shares}
\end{figure}

We consider the same Couette flow at $R = 400 ~\ (R_{\tau}=34)$ used in the 2D example, and we set the filter frequency $\omega_c=m\omega_0 = 0.2$. This corresponds to a $\bar{\mathbf{U}}$ containing approximately $90\%$ of the total energy. The first three response and forcing modes are shown in figures \ref{fig:3d3c_psi} and \ref{fig:3d3c_phi} respectively. The response modes notably resemble meandering streak like structures. However, although not shown here, there is little resemblance to the DNS fluctuations. To analyze the effect of the filter frequency we performed this analysis over a range of $\omega_c$ and time windows across our simulations. For a range of $\omega_c \in [0,0.4]$ and $t_0$ such that $t \in [t_0,t0+T]$. For each interval and cutoff frequency we compute the space-time canonical modes and quantify what percentage of the DNS fluctuation energy can be represented  by the first $k$ modes over a window $[0,T]$
\begin{equation}
  s_k=\frac{\sum_{j=1}^{k}\big|\langle\boldsymbol{\psi}_j^{H}\mathbf{W}\boldsymbol{u}'\rangle\big|^2}
           {\langle\boldsymbol{u}'^{H}\mathbf{W}\boldsymbol{u}'\rangle},
  \qquad
  \langle\boldsymbol{\Psi}^{H}\mathbf{W}\boldsymbol{\Psi}\rangle=\mathbf{I},
\end{equation}
where $\boldsymbol{u}'$ is the DNS fluctuation and $\langle,\rangle$ is the space-time inner product. Figure \ref{fig:3d3c_shares} shows a scatter plot -- over windows $t_0$ -- of the share of the energy captured in the leading and first 6 modes. On average the leading response mode can only capture $<5\%$ of the true fluctuation energy. The case shown in figures \ref{fig:3d3c_psi} and \ref{fig:3d3c_phi}  -- which represents one of the best case scenarios --  is highlighted with black circles. Even in this case, the mode shapes do not resemble the DNS fluctuations. Even at this low Reynolds number, the fully 3D flow field is likely too nonlinear -- comprising the interaction of too many streamwise wavenumbers  to accurately capture using linear methods.  We present these results primarily as a demonstration of our ability to compute space-time resolvent modes about arbitrarily time varying 3D flows -- an application for which a dense space time operator would require close to 60 TB. 

\begin{table}
\centering
\begin{tabular}{lrrrrr}
\toprule
 & & \multicolumn{2}{c}{canonical modes} & \multicolumn{2}{c}{resolvent operator, memory} \\
\cmidrule(lr){3-4}\cmidrule(lr){5-6}
mean flow & $n$ & run time & memory & full matrix & sparse LU \\
\midrule
1D, $\bar{\mathbf U}(y,t)$ & 66 & 5.6~s & 84~MB & 2.6~GB & 40~MB \\
2D, $\bar{\mathbf U}(y,z,t)$ & 1122 & 49~s & 640~MB & 750~GB & 11~GB \\
3D, $\bar{\mathbf U}(x,y,z,t)$ & 10098 & 12~min & 5~GB & 59~TB & 910~GB \\
\bottomrule
\end{tabular}
\caption{Cost of the canonical modes and memory of the space-time resolvent operator, for mean flows with arbitrary time dependence. $n$ is the number of unknowns per time step. All rows have $N_t=200$ time steps and $r=3$ modes. Run time and peak memory are measured on a laptop (Apple M1, 8 cores, 16~GB, MATLAB). Dense: the operator alone\ requires $16(nN_t)^2$ bytes, without the work space memory required for SVD. Sparse LU (estimate): $24\,c\,n^2N_t$ bytes with $c=2$.}
\label{tab:cost}
\end{table}


%% file: discussion.tex
\section{Discussion}\label{sec:discussion}
\begin{figure}
    \centering
    \includegraphics[width=0.995\textwidth]{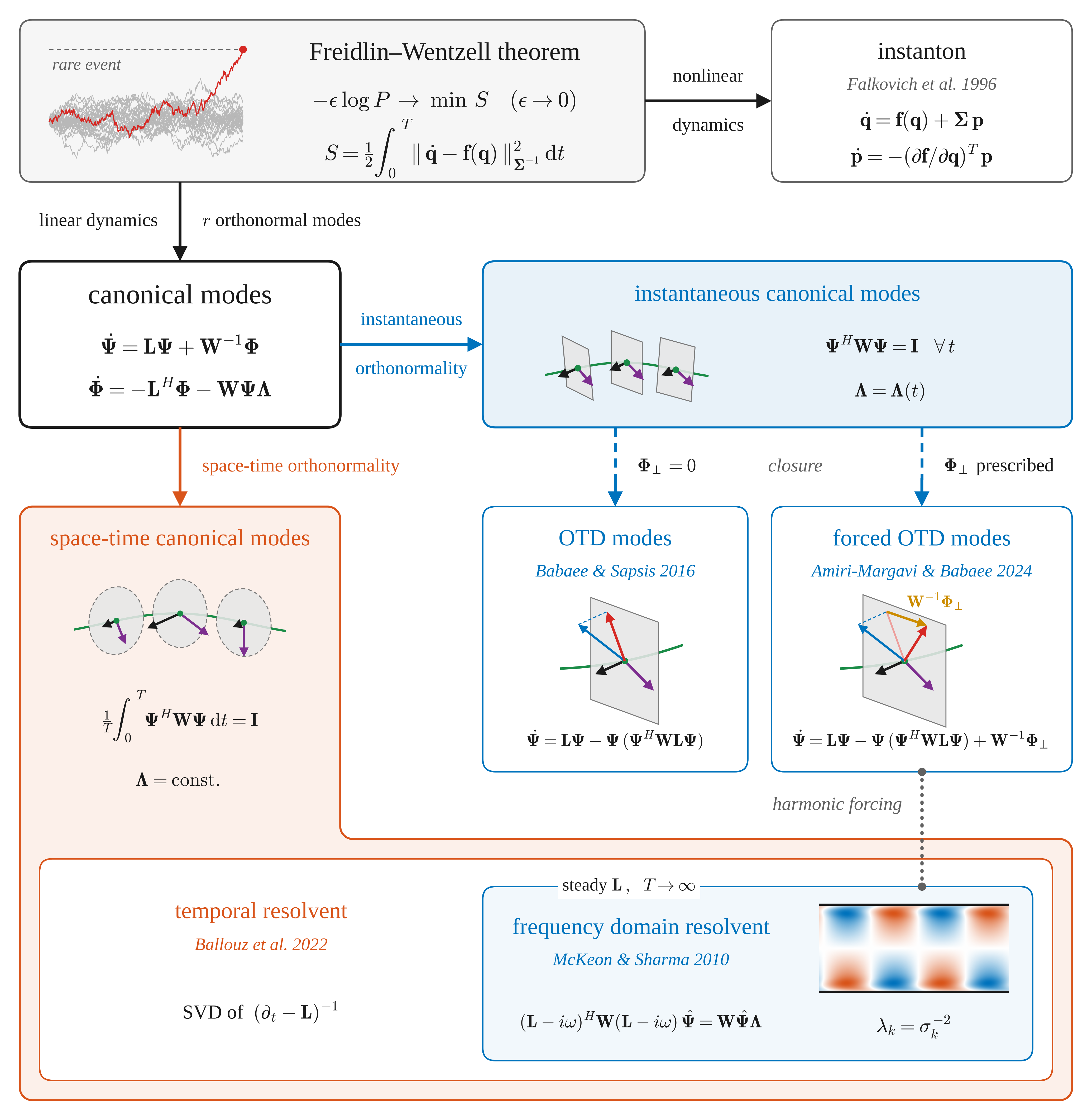}
    \caption{Illustration of relationships between equations driven modal analysis techniques.}
    \label{fig:modal_theory_chart}
\end{figure}

In this work we developed a unified theory of equations-driven modal analysis for dynamical systems aimed at bridging resolvent analysis and optimally time dependent (OTD) theory. From the Freidlin-Wentzell theorem -- which describes the response of weakly forced dynamical systems -- we derived a Hamiltonian system which for linear dynamics admits modal solutions. We define these solutions as canonical modes, and demonstrate that depending on the type of orthonormality enforced these canonical modes include both resolvent and OTD modes as special cases. This unified theory is illustrated in figure \ref{fig:modal_theory_chart}. 
A critical link in this unified theory is that under space-time (resolvent type) orthonormality, the Hamiltonian system of equations derived here is equivalent to the SVD of the resolvent operator -- they are Legendre transforms of each other. This enables highly efficient computation of temporal resolvent modes about arbitrarily time dependent velocity profiles using an iterative scheme where the primary and adjoint equations are solved forward and backward in time. Since the equations are integrated in time, our method requires no storing of large space-time matrices. In the 3-dimensional case described in \S\ref{sec:results_3d} the resolvent operator would be approximately 59 Terabytes. However some numerical challenges remain. For the instantaneous (OTD-type) orthonormal modes forward integration from arbitrary initial conditions remains a challenge for large dynamical systems due to the instability of the adjoint equation. Another avenue of future work is in formalizing the connections between canonical modes and data-driven modal analysis methods like proper orthogonal decomposition (POD) or dynamic mode decomposition (DMD), whose connection to resolvent analysis have already been established in the literature.

%% file: appendix_solver.tex
\section{Discretization and time stepping}\label{app:solver}

Table~\ref{tab:discretization} lists the discretization details of the canonical equations integrated in C-S iteration used to compute the space-time canonical modes. All solvers advance $\mathbf{x} = \mathbf{R}\mathbf{q}$ with $\mathbf{W} = \mathbf{R}^H\mathbf{R}$, so that the energy is $|\mathbf{x}|^2$. Below, $\mathbf{L}$ denotes the operator in these coordinates. The forcing $\mathbf{f}_k$ is constant over each time step and the operator is evaluated at the midpoint, $\mathbf{L}_k = \mathbf{L}(t_{k+1/2})$ \footnote{Integration of the canonical system for the 2D jet requires a very small time step, so in that case the forcing is held constant over 8 time steps to save memory.}. In 1D we use the matrix exponential,
\begin{equation}
\mathbf{x}_{k+1} = e^{\mathbf{L}_k\Delta t}\,\mathbf{x}_k + \left(\int_0^{\Delta t} e^{\mathbf{L}_k s}\,ds\right)\mathbf{f}_k.
\end{equation}
In 2 and 3 dimensions this matrix can be too large to store for every step. In that case the operator $\mathbf{L} = \mathbf{L}_\nu + \mathbf{L}_c(t)$ is split into viscous and convective parts and the integration is then performed as
\begin{align}
\mathbf{x}^{(1)} &= e^{\mathbf{L}_\nu\Delta t/2}\,\mathbf{x}_k + \mathbf{S}\,\mathbf{f}_k, \qquad \mathbf{S} = \int_0^{\Delta t/2} e^{\mathbf{L}_\nu s}\,ds, \\
\mathbf{x}^{(2)} &= \sum_{j=0}^{4}\frac{(\Delta t\,\mathbf{L}_{c,k})^j}{j!}\,\mathbf{x}^{(1)}, \\
\mathbf{x}_{k+1} &= e^{\mathbf{L}_\nu\Delta t/2}\,\mathbf{x}^{(2)} + \mathbf{S}\,\mathbf{f}_k.
\end{align}
The viscous part is exact and does not couple the harmonics, while the convective part is applied without forming a matrix. Stability requires $|\mathbf{L}_c|\Delta t < 2.8$. Both schemes are second order in $\Delta t$.
Time  integration of quantities such as $\mathbf{\Psi}^H\mathbf{W}\mathbf{\Psi}$ is done using the trapezoidal rule. We don not perform this operator splitting for the 2D jet case, which is instead integrated using a 4th order Runge-Kutta scheme with a much smaller time step.

\begin{table}
\centering
\small
\setlength{\tabcolsep}{4pt}
\begin{tabular}{lcccc}
 & 1D & 2D & 3D & 2D jet \\ \hline
Mean flow & $U(y,t)$ & $[U,V,W](y,z,t)$ & $[U,V,W](x,y,z,t)$ & $[U,V](x,y,t)$ \\
Wall-normal ($y$) & Chebyshev & Chebyshev & Chebyshev & Fourier, $|l|\le 42$ \\
Points in $y$ & 128 & 35 & 35 & 128 \\
Spanwise & one $k_z$ & Fourier, $|n|\le 8$ & Fourier, $|n|\le 8$ & -- \\
Streamwise & one $k_x$ & one $k_x$ & Fourier, $|m|\le 4$ & Fourier, $|m|\le 42$ \\
Unknowns & 126 & 1122 & 10098 & 7224 \\
Boundaries in $y$ & \multicolumn{3}{c}{$v = \partial_y v = \eta = 0$} & periodic \\
Quadrature in $y$ & \multicolumn{3}{c}{Clenshaw--Curtis} & uniform grid \\
Time step & exponential & Strang splitting & Strang splitting & 4th-order Runge--Kutta \\
$\Delta t$ & 0.014 & 0.25 & 0.2 & 0.00625 \\ \hline
\end{tabular}
\caption{Details of numerical integration of canonical equations in C-S iteration. 1D: $Re_\tau=186$ channel with wavelet forcing, time in $h/u_\tau$. 2D3C and 3D: plane Couette flow at $R=400$, 2D jet: $R=u_m H/\nu=10^4$.}
\label{tab:discretization}
\end{table}


%% file: appendix_numerics.tex
\section{Implementation Details}\label{app:implementation}
If we define the composite variable $\mathbf{U} \equiv[\Psi,\Phi]^T \in \mathbb{C}^{2n \times r}$ we can write 
\begin{equation}
    \boldsymbol{\Lambda} = \mathbf{U}^H
    \mathbf{Q}
    \mathbf{U}
    -\dot{\mathbf{A}}
\end{equation}
where
\begin{equation}
    \mathbf{Q}=
    \begin{bmatrix}
        \mathbf{L}^H\mathbf{W}\mathbf{L} + \mathbf{W}\mathbf{L}^2+\mathbf{W}\dot{\mathbf{L}} 
        &
        \mathbf{W}\mathbf{L}\mathbf{W}^{-1}
        \\
        \mathbf{L}
        &
        \mathbf{W}^{-1}
    \end{bmatrix}
\end{equation}
and we note that $\boldsymbol{\Lambda}\in\mathbb{C}^{r \times r}$.
Additionally, defining
\begin{align}
    \mathbf{B}
    &=
    \begin{bmatrix}
        \mathbf{L} & \mathbf{W}^{-1} \\
        \mathbf{0} & -\mathbf{L}^H
    \end{bmatrix}
    \\
     \mathbf{C}
    &=
    \begin{bmatrix}
        \mathbf{0} & \mathbf{0} \\
        -\mathbf{W} & \mathbf{0}
    \end{bmatrix}
\end{align}
allows us to write the system of equations governing the canonical response and forcing modes $\boldsymbol{\Psi}, \boldsymbol{\Phi} \in \mathbb{C}^{n \times r}$ in terms of the composite solution $\mathbf{U}$ in general matrix form as 
\begin{equation}\label{eq:ode_gen}
    \frac{\partial \mathbf{U}}{\partial t} = \mathbf{B}\mathbf{U} + \mathbf{C}\mathbf{U}\left(\mathbf{U}^H \mathbf{Q} \mathbf{U} -\dot{\mathbf{A}}\right)
\end{equation}
where $\mathbf{B}, \mathbf{C}, \mathbf{Q} \in \mathbb{C}^{2n \times 2n}$. 

\subsection{Change of Variables}
For the Navier-Stokes equations the system of ODEs (\ref{eq:ode_gen}) is very stiff and not amenable to explicit numerical integration. Therefore, we rely on implicit schemes, which rely on explicit knowledge of the Jacobian of the right hand side of (\ref{eq:ode_gen}). Specifically to be compatible with existing numerical integration packages in Matlab and Python we must reformulate (\ref{eq:ode_gen}) as a system of real valued equations. To this end we define $V\equiv [\operatorname{Re}(U),\operatorname{Im}(U)]^T=[U_r,U_i]^T$. For simplicity we will refer to the real and imaginary parts of any quantity $X=X_r+iX_i$. First we define $\Lambda \ \equiv \left(U^H Q U\right) = \Lambda_r + i \Lambda_i$ which we can expand as
\begin{align}
    \Lambda &= \left((U_r-iU_i)^T (Q_r+iQ_i) (U_r+iU_i)\right) \\ 
    \Lambda &= \left((U_r-iU_i)^T (Q_rU_r+iQ_iU_r + iQ_rU_i -Q_iU_i) \right) \\ 
    \Lambda &= \left(U_r^TQ_rU_r+iU_r^TQ_iU_r + iU_r^TQ_rU_i - U_r^TQ_iU_i\right)  - i \left(U_i^TQ_rU_r + iU_i^TQ_iU_r + iU_i^TQ_rU_i - U_i^TQ_iU_i\right) \\
    \Lambda &= \left(U_r^TQ_rU_r+iU_r^TQ_iU_r + iU_r^TQ_rU_i - U_r^TQ_iU_i\right)  -  \left(iU_i^TQ_rU_r - U_i^TQ_iU_r - U_i^TQ_rU_i - iU_i^TQ_iU_i\right).
\end{align}
Grouping the real and imaginary terms we find
\begin{align}
    \Lambda_r &= U_r^TQ_rU_r - U_r^TQ_iU_i + U_i^TQ_iU_r + U_i^TQ_rU_i \\
    \Lambda_i &= U_r^TQ_iU_r + U_r^TQ_rU_i - U_i^TQ_rU_r + U_i^TQ_iU_i.
\end{align}
\begin{align}
    \Lambda_r &= U_r^T\left(Q_rU_r - Q_iU_i\right) + U_i^T\left(Q_iU_r + Q_rU_i\right) \\
    \Lambda_i &= U_r^T\left(Q_iU_r + Q_rU_i\right) - U_i^T\left(Q_rU_r - Q_iU_i\right),
\end{align}
which may be written in matrix form as
\begin{align}
    \Lambda_r &= 
    \begin{bmatrix}
        U_r & U_i
    \end{bmatrix}
    \begin{bmatrix}
      Q_r & -Q_i  \\
      Q_i & Q_r
    \end{bmatrix}
    \begin{bmatrix}
        U_r \\ U_i
    \end{bmatrix}  \label{eq:lambda_r} 
    \\
    \Lambda_i &=
    \begin{bmatrix}
        U_r & U_i
    \end{bmatrix}
    \begin{bmatrix}
      Q_i & Q_r  \\
      -Q_r & Q_i
    \end{bmatrix}
    \begin{bmatrix}
        U_r \\ U_i
    \end{bmatrix}. \label{eq:lambda_i} 
\end{align}
It will be convenient to define the \textit{realify} operation defined for generic matrix $A \in \mathbb{C}^{m \times n}$ as 
\begin{equation}\label{eq:realify}
    \tilde{A} \equiv \operatorname{realify}(A) \equiv
    \begin{bmatrix}
        A_r & -A_i \\
        A_i & A_r
    \end{bmatrix}
\end{equation}
such that $[\operatorname{Re}(Ax),\operatorname{Im}(Ax)]^T = \tilde{A}[\operatorname{Re}(x),\operatorname{Im}(x)]^T$.
We also define 
\begin{equation}\label{eq:realify_i}
    \tilde{A}^i\equiv\operatorname{realify}(-iA) =\operatorname{realify}(A_i-iA_r) =  
    \begin{bmatrix}
        A_i & A_r \\
        -A_r & A_i
    \end{bmatrix}.
\end{equation}
This allows us to write (\ref{eq:lambda_r}) and (\ref{eq:lambda_i}) compactly as 
\begin{align}
    \Lambda_r &= V^T\tilde{Q}V \label{eq:lambda_r_compact} \\
    \Lambda_i &= V^T\tilde{Q}^iV \label{eq:lambda_i_compact}
\end{align}
where we recall that $V=[U_r,U_i]^T$. Expanding (\ref{eq:ode_gen}) into its real and imaginary parts gives
\begin{align}
    \partial_t U_r + i \partial_t U_i  =& (B_r +i B_i)(U_r + i U_i) + (C_r + iC_i)(U_r+iU_i)(\Lambda_r +i \Lambda_i)\\
    \partial_t U_r + i \partial_t U_i  =& (B_rU_r +i B_iU_r + i B_r U_i - B_iU_i) + (C_rU_r + iC_iU_r + iC_rU_i - C_iU_i)(\Lambda_r +i \Lambda_i)\\
    \begin{split}
    \partial_t U_r + i \partial_t U_i  =& (B_rU_r +i B_iU_r + i B_r U_i - B_iU_i) + (C_rU_r\Lambda_r + iC_iU_r\Lambda_r + iC_rU_i\Lambda_r - C_iU_i\Lambda_r)  \\ & + (iC_rU_r\Lambda_i - C_iU_r\Lambda_i  - C_rU_i\Lambda_i - iC_iU_i\Lambda_i),
    \end{split}
\end{align}
from which we can write two ODEs for $U_r$ and $U_i$
\begin{align}
    \partial_t U_r &= B_rU_r - B_iU_i + (C_rU_r\Lambda_r - C_iU_i\Lambda_r - C_iU_r\Lambda_i - C_rU_i\Lambda_i  ) \\
    \partial_t U_i &= B_iU_r + B_rU_i + (C_iU_r\Lambda_r + C_rU_i\Lambda_r + C_rU_r\Lambda_i - C_iU_i\Lambda_i  )
\end{align}
\begin{align}
    \partial_t U_r &= B_rU_r - B_iU_i + (C_rU_r - C_iU_i)\Lambda_r - (C_iU_r + C_rU_i)\Lambda_i   \\
    \partial_t U_i &= B_iU_r + B_rU_i + (C_iU_r + C_rU_i)\Lambda_r + (C_rU_r - C_iU_i)\Lambda_i.  
\end{align}
These expressions can be combined to write
\begin{equation}
\frac{\partial}{\partial_t}
\begin{bmatrix}
U_r\\
U_i
\end{bmatrix}
=
\begin{bmatrix}
B_r & -B_i\\
B_i & B_r
\end{bmatrix}
\begin{bmatrix}
U_r\\
U_i
\end{bmatrix}
+
\begin{bmatrix}
C_r & -C_i\\
C_i & C_r
\end{bmatrix}
\begin{bmatrix}
U_r\\
U_i
\end{bmatrix}
\Lambda_r
-
\begin{bmatrix}
C_i & C_r\\
-C_r & C_i
\end{bmatrix}
\begin{bmatrix}
U_r\\
U_i
\end{bmatrix}
\Lambda_i.
\end{equation}
Now we use (\ref{eq:realify}), (\ref{eq:realify_i}),  (\ref{eq:lambda_r_compact}), and (\ref{eq:lambda_i_compact}) to write the above expression in a more compact form 
\begin{equation}\label{eq:ode_final}
    \partial_tV= \tilde{B}V + \tilde{C}V\left(V^T \tilde{Q} V \right) - \tilde{C}^iV \left(V^T\tilde{Q}^i V \right)
\end{equation}
where $\tilde{B},\tilde{C},\tilde{C}^i,\tilde{Q},\tilde{Q}^i \in \mathbb{R}^{4n \times 4n}$, and $V \in \mathbb{R}^{4n \times r}$. We note that in practice (\ref{eq:ode_final}) is implemented as
\begin{equation}\label{eq:ode_final_vec}
    \partial_t\operatorname{vec}(V)= \operatorname{vec}\left(\tilde{B}V + \tilde{C}V\left(V^T \tilde{Q} V \right) - \tilde{C}^iV \left(V^T\tilde{Q}^i V \right) \right)
\end{equation}
where $\operatorname{vec}(A)$ is the \textit{vectorization} operation
\begin{equation}\label{eq:vec}
    \operatorname{vec}(A): \mathbb{R}^{m \times n} \rightarrow \mathbb{R}^{mn \times 1}.
\end{equation}

\subsection{Jacobian}
The Jacobian of the vectorized and realified ODE (\ref{eq:ode_final}) can be constructed by considering the following two functions  
\begin{align}
    F_1(X) &= BX \\
    F_2(X) &= CX\left(X^T Q X\right)
\end{align}
where $F_\alpha, X \in \mathbb{R}^{n \times 1}$ and $B, C, Q \in \mathbb{R}^{n \times n}$. To define and compute the derivatives $\frac{\partial F}{\partial X}$ we first note the following identities of the vectorization operation (\ref{eq:vec})
\begin{equation} \label{eq:vec_ident}
    \operatorname{vec}(ABC) = \left(C^T \otimes A \right) \operatorname{vec}(B) = \left(I_n \otimes AB \right) \operatorname{vec}(C)
\end{equation}
where $\otimes$ denotes the Kronecker product and $I_n$ is the $(n\times n)$ identity matrix. We then define the matrix derivative
\begin{equation}\label{eq:jacobian_def}
    \frac{\partial F}{\partial X} \equiv \frac{\partial \operatorname{vec}(F)}{\partial \operatorname{vec}(X)} \in \mathbb{R}^{mn\times mn}.
\end{equation}
We first consider $F_1(X) = BX $,
\begin{equation}
    d\operatorname{vec}(F_1) = d\operatorname{vec}(BX) = \operatorname{vec}(BdX) = \left(I_n \otimes B \right)\operatorname{vec}(dX)
\end{equation}
so
\begin{equation}\label{eq:dF1dX}
    \frac{\partial\operatorname{vec}(F_1)}{\partial\operatorname{vec}(X)} = \left(I_n \otimes B \right)
\end{equation}
where we used the second identity in (\ref{eq:vec_ident}). Next we consider $F_2(X)=CX\left(X^T Q X\right)$
\begin{align}
    d\operatorname{vec}(F_2)&=d\operatorname{vec}\left(CX\left(X^T Q X\right)\right) \\
    d\operatorname{vec}(F_2)&=\operatorname{vec}\left(CdX\left(X^T Q X\right)\right) + \operatorname{vec}\left(CX\left(dX^T Q X\right)\right)+\operatorname{vec}\left(CX\left(X^T Q dX\right)\right).
\end{align}
Taking each term in turn we can use the identities (\ref{eq:vec_ident}) to find for term 1
\begin{equation}\label{eq:dterm1}
    \operatorname{vec}\left(CdX\left(X^T Q X\right)\right) 
   =\left(\left(X^T Q X\right)^T \otimes C \right)\operatorname{vec}\left(dX\right). 
\end{equation}
For term 2,
\begin{equation}\label{eq:dterm2}
    \operatorname{vec}\left(CX\left(dX^T Q X\right)\right) = \left((QX)^T \otimes CX \right) \operatorname{vec}(dX^T) = \left(X^T Q ^T \otimes CX \right) K \operatorname{vec}(dX).
\end{equation}
where $K$ is the commutation matrix defined such that $K \operatorname{vec}(A)=\operatorname{vec}(A^T)$. Finally term 3,
\begin{equation}\label{eq:dterm3}
    \operatorname{vec}\left(CX\left(X^T Q dX\right)\right)= \left(I_r \otimes C X X^T Q \right)\operatorname{vec}(dx).
\end{equation}
Combining (\ref{eq:dterm1}), (\ref{eq:dterm2}), and (\ref{eq:dterm3}) gives
\begin{equation}\label{eq:dF2dX}
    \frac{\partial\operatorname{vec}(F_2)}{\partial\operatorname{vec}(X)} = \left(\left(X^T Q X\right)^T \otimes C \right) + \left(X^T Q ^T \otimes CX \right) K + \left(I_r \otimes C X X^T Q \right).
\end{equation}
The Jacobian of (\ref{eq:ode_final}) may then be constructed using the results (\ref{eq:dF1dX}) and (\ref{eq:dF2dX}).

\subsection{Orthonormality Enforcement}\label{app:steifel}
In theory the system (\ref{eq:ode_gen}) preserves the orthonormality of (an initially orthonormal) initial condition for all time. In practice however, small numerical errors accumulate over time and cause the norm of the solution to drift off the Stiefel manifold. One strategy to account for this is to perform a Gram-Schmidt orthonormalization at each time step -- this is the approach often taken in the OTD context. However, if one relies on implicit solvers implemented in existing software packages this is not -- in general -- implementable. We take an alternate approach where we directly project the dynamics onto the Stiefel manifold. Given a general dynamical system
\begin{equation}
    \frac{\partial \mathbf{X}}{\partial t} = \mathbf{F}\left(\mathbf{X}\right)
\end{equation}
governing a matrix variable $\mathbf{X} \in \mathbb{R}^{n\times r}$ with known Jacobian
\begin{equation}
    \mathbf{J}_0 = \frac{\partial \mathbf{F}}{\partial \mathbf{X}}
\end{equation}
defined in the sense of (\ref{eq:jacobian_def}).  We augment the dynamical system
\begin{equation}
    \frac{\partial \mathbf{X}}{\partial t} = \mathbf{F}\left(\mathbf{X}\right) - \mathbf{X}\mathbf{S}
\end{equation}
where
\begin{equation}
    \mathbf{S}(\mathbf{X}) \equiv \frac{1}{2}\left(\mathbf{X}^T \mathbf{W}_1\mathbf{F} + \mathbf{F}^T\mathbf{W}_1\mathbf{X}
    \right).
\end{equation}
So here we derive the Jacobian of $\mathbf{g}\equiv \mathbf{X}\mathbf{S}$, which is defined as
\begin{align}
   d \operatorname{vec}(X) = \operatorname{vec}(d \mathbf{X}\mathbf{S}) +\operatorname{vec}(\mathbf{X}d\mathbf{S}).
\end{align}
The first term is given by
\begin{align}
    \mathbf{s}_1 \equiv \operatorname{vec}(d \mathbf{X}\mathbf{S})= \operatorname{vec}(\mathbf{I}d \mathbf{X}\mathbf{S})=\left(\mathbf{S}^T \otimes \mathbf{I}\right)\operatorname{vec}(d\mathbf{X})
\end{align}
with Jacobian
\begin{align}
    \mathbf{J}_{s_1} \equiv   \frac{\partial\operatorname{vec}(\mathbf{s}_1)}{\partial\operatorname{vec}(\mathbf{X})}  =\left(\mathbf{S}^T \otimes \mathbf{I}\right). \label{eq:Js1}
\end{align}
Now we turn to the second term 
\begin{align}
    \mathbf{s}_2 &=\operatorname{vec}(\mathbf{X}d\mathbf{S})
    \\
     \mathbf{s}_2&= \frac{1}{2}
     \operatorname{vec}
     \left(\mathbf{X}\left(d\mathbf{X}^T\mathbf{W}_1\mathbf{F} + \mathbf{X}^T\mathbf{W}_1d\mathbf{F} + d\mathbf{F}^T\mathbf{W}_1
     \mathbf{X} + \mathbf{F}^T\mathbf{W}_1 d\mathbf{X}  
\right)
     \right)
\end{align}
We will again derive the Jacobian of this term one sub-term at a time. The first sub-term is
\begin{align}
    \operatorname{vec}\left(\mathbf{X}d\mathbf{X}^T\mathbf{W}_1\mathbf{F}\right) &= \left(\left(\mathbf{W}_1\mathbf{F}   \right)^T \otimes \mathbf{X}\right)\operatorname{vec}(d\mathbf{X}^T)
    \\
    \operatorname{vec}\left(\mathbf{X}d\mathbf{X}^T\mathbf{W}_1\mathbf{F}\right) &= \left(\mathbf{F}^T\mathbf{W}_1^T \otimes \mathbf{X}\right)\mathbf{K}_{n \times r}\operatorname{vec}(d\mathbf{X}),
\end{align}
the second is
\begin{align}
    \mathbf{X}\mathbf{X}^T\mathbf{W}_1d\mathbf{F} = \left(\mathbf{I}_r \otimes \mathbf{X}\mathbf{X}^T\mathbf{W}_1\right)\operatorname{vec}(d\mathbf{F}),
\end{align}
the third is
\begin{align}
    \mathbf{X}d\mathbf{F}^T\mathbf{W}_1
     \mathbf{X} &= \left(\left(\mathbf{W}_1 \mathbf{X} \right)^T \otimes \mathbf{X} \right)\operatorname{vec}(d\mathbf{F}^T)
     \\
     \mathbf{X}d\mathbf{F}^T\mathbf{W}_1
     \mathbf{X} &= \left(\mathbf{X}^T\mathbf{W}_1^T \otimes \mathbf{X} \right)\operatorname{vec}(d\mathbf{F}^T)
     \\
     \mathbf{X}d\mathbf{F}^T\mathbf{W}_1
     \mathbf{X} &= \left(\mathbf{X}^T\mathbf{W}_1^T \otimes \mathbf{X} \right)\mathbf{K}_{n \times r}\operatorname{vec}(d\mathbf{F})
\end{align}
and finally the fourth sub-term is given by
\begin{align}
     \mathbf{X}\mathbf{F}^T\mathbf{W}_1 d\mathbf{X}  &= \left(\mathbf{I}_r \otimes \mathbf{X}\mathbf{F}^T\mathbf{W}_1  \right)\operatorname{vec}(d\mathbf{X}).
\end{align}
Now, noting that 
\begin{equation}
    \frac{\operatorname{vec}(d\mathbf{F})}{\operatorname{vec}(d\mathbf{X})} =\frac{d\operatorname{vec}(\mathbf{F})}{d\operatorname{vec}(\mathbf{X})} = \mathbf{J}_0
\end{equation}
We can write
\begin{align}
\mathbf{J}_{s_2} &\equiv   \frac{\partial\operatorname{vec}(\mathbf{s}_2)}{\partial\operatorname{vec}(\mathbf{X})}
\\
     \mathbf{J}_{s_2} & =
     \frac{1}{2}
     \left(
     \left(\mathbf{F}^T\mathbf{W}_1^T \otimes \mathbf{X}\right)\mathbf{K}_{n \times r} +
     \left(\mathbf{I}_r \otimes \mathbf{X}\mathbf{X}^T\mathbf{W}_1\right)\mathbf{J}_0 +
     \left(\mathbf{X}^T\mathbf{W}_1^T \otimes \mathbf{X} \right)\mathbf{K}_{n \times r} \mathbf{J}_0 +
     \left(\mathbf{I}_r \otimes \mathbf{X}\mathbf{F}^T\mathbf{W}_1  \right)
     \right) \label{eq:Js2}
     .
\end{align}
The total Jacobian for the projection term is then
\begin{equation}
    \mathbf{J}_s \equiv \frac{\partial }{\partial\mathbf{X}}\left(\mathbf{X}\mathbf{S}\right) = \mathbf{J}_{s_1} + \mathbf{J}_{s_2}
\end{equation}
which can then be included in the total Jacobian term supplied to the numerical solver.